\documentclass[journal]{IEEEtran}
\usepackage[T1]{fontenc}
\usepackage[utf8]{inputenc}
\usepackage{amsmath,amssymb,amsfonts,bm}
\usepackage{hhline}
\usepackage{graphicx}
\usepackage{booktabs}
\usepackage{array}
\usepackage{multirow}
\usepackage{cite}
\usepackage{url}
\usepackage{xspace}
\usepackage[ruled,vlined,linesnumbered]{algorithm2e}

\newtheorem{theorem}{Theorem}
\newtheorem{proposition}{Proposition}
\newtheorem{corollary}{Corollary}
\newtheorem{lemma}{Lemma}
\newtheorem{remark}{Remark}

\newcommand{\bh}{\mathbf{h}}
\newcommand{\bF}{\mathbf{F}}
\newcommand{\bG}{\mathbf{G}}
\newcommand{\bH}{\mathbf{H}}
\newcommand{\bW}{\mathbf{W}}
\newcommand{\bx}{\mathbf{x}}

\newcommand{\bs}{\mathbf{s}}
\newcommand{\ba}{\mathbf{a}}
\newcommand{\bw}{\mathbf{w}}
\newcommand{\bu}{\mathbf{u}}
\newcommand{\bn}{\mathbf{n}}
\newcommand{\bfv}{\mathbf{f}}
\newcommand{\bI}{\mathbf{I}}
\newcommand{\bD}{\mathbf{D}}
\newcommand{\bDelta}{\boldsymbol{\Delta}}
\newcommand{\bOmega}{\boldsymbol{\Omega}}
\newcommand{\bM}{\mathbf{M}}
\newcommand{\bQ}{\mathbf{Q}}
\newcommand{\bPhi}{\boldsymbol{\Phi}}
\newcommand{\bgamma}{\boldsymbol{\gamma}}
\newcommand{\bbeta}{\boldsymbol{\beta}}
\newcommand{\rf}{{\rm RF}}
\newcommand{\BB}{{\rm BB}}
\newcommand{\cK}{\mathcal{K}}
\newcommand{\cS}{\mathcal{S}}
\newcommand{\cT}{\mathcal{T}}
\newcommand{\cG}{\mathcal{G}}
\newcommand{\Nrf}{N_{\rm RF}}
\newcommand{\Rstar}{R^{\star}}
\newcommand{\TTS}{\mathrm{TTS}}
\newcommand{\XYQ}{XY-QAOA\xspace}
\newcommand{\PQ}{P-QAOA\xspace}
\newcommand{\WSQ}{WS-QAOA\xspace}

\newcommand{\ampMedRfiveKtwentyfour}{3}
\newcommand{\ampMedSectorKsixteen}{148}
\newcommand{\ampMedSectorKthirtytwo}{1888}
\newcommand{\ampXYEightKthirtytwo}{243}
\newcommand{\ampXYEightKtwelve}{13}
\newcommand{\barGreedyKtwenty}{84}
\newcommand{\barGreedyMax}{87}
\newcommand{\barGreedyMin}{76}
\newcommand{\bestPedCKtwenty}{94}
\newcommand{\bestPedCKtwentyfour}{100}
\newcommand{\bestPedCNameKtwenty}{tabu search with $I=4$}
\newcommand{\bestPedCNameKtwentyfour}{tabu search with $I=4$}
\newcommand{\bestPedQKtwenty}{65}
\newcommand{\bestPedQKtwentyfour}{60}
\newcommand{\binErrMax}{0.03}
\newcommand{\budgetPedwspeightKtwenty}{140}
\newcommand{\budgetPedwspeightKtwentyfour}{120}
\newcommand{\buildKtwentyfourUs}{171}
\newcommand{\ceilingMinGap}{6.1}
\newcommand{\covWSKtwenty}{66}
\newcommand{\covWsclKtwenty}{62}
\newcommand{\covXYKtwenty}{42}
\newcommand{\decPerSampleKtwenty}{3.8\,\ensuremath{\mu}s}
\newcommand{\decodeTimeKtwenty}{7.7}
\newcommand{\dickeTwoQKtwenty}{668}
\newcommand{\encLossCrowd}{20.4}
\newcommand{\encLossSector}{0.02}
\newcommand{\etaGreedyKtwenty}{99.4}
\newcommand{\etaPCKtwenty}{94.1}
\newcommand{\etaRandKthirtytwo}{91.2}
\newcommand{\etaXYKthirtytwo}{97.1}
\newcommand{\etaXYKtwelve}{99.9}
\newcommand{\exhTimeKthirtytwo}{30}
\newcommand{\fixList}{warm-start sampling at $K\in\{12, 16, 20\}$ and tabu search with $I=4$, $8$, and $16$ at $K=24$, $28$, and $32$}
\newcommand{\fixProcKtwenty}{warm-start sampling}
\newcommand{\fracBelowOneWSKtwenty}{44}
\newcommand{\gammaCurrentXYMax}{\ensuremath{2.0\times10^{8}}}
\newcommand{\gammaCurrentXYMin}{\ensuremath{8.8\times10^{3}}}
\newcommand{\gammaIdealXYMax}{460}
\newcommand{\gammaIdealXYMin}{14}
\newcommand{\gammaMapDecMin}{1.5}
\newcommand{\gammaVbsWSIdealMin}{5.6}
\newcommand{\gammaWSAtKsixteen}{1.74}
\newcommand{\gammaWSAtKtwelve}{3.43}
\newcommand{\gammaWSAtKtwenty}{1.19}
\newcommand{\gammaWSAtKtwentyeight}{8.75}
\newcommand{\gammaWSAtKtwentyfour}{5.20}
\newcommand{\gammaWSCIhiKtwenty}{1.46}
\newcommand{\gammaWSCIhiKtwentyfour}{10.19}
\newcommand{\gammaWSCIloKtwenty}{0.87}
\newcommand{\gammaWSCIloKtwentyfour}{3.09}
\newcommand{\gammaWSDecTenMin}{4.0}
\newcommand{\gammaWSoldPortfolioKtwentyfour}{0.97}
\newcommand{\greedyHBFzfcb}{97.1}
\newcommand{\greedyMetCodebook}{64}
\newcommand{\greedyMetKtwenty}{74}
\newcommand{\greedyMetMaxEthree}{84}
\newcommand{\greedyMetMinEthree}{62}
\newcommand{\greedyMetMten}{54}
\newcommand{\greedyMetRfive}{60}
\newcommand{\greedyMinK}{98.9}
\newcommand{\greedyTimeKtwenty}{0.45}
\newcommand{\greedyTimeMax}{0.59}
\newcommand{\greedyWinsKtwenty}{28}
\newcommand{\greedyWorstKtwenty}{96.2}
\newcommand{\greedyWorstRfive}{88.1}
\newcommand{\greedyXRfiveKtwentyfour}{98.5}
\newcommand{\greedyXSectorKtwentyfour}{100.0}
\newcommand{\hbfPmGap}{0.02}
\newcommand{\heurLossCrowd}{17.0}
\newcommand{\heurLossSector}{0.08}
\newcommand{\lamFez}{\ensuremath{5.2\times10^{-3}}}
\newcommand{\layerTwoQKtwenty}{230}
\newcommand{\mNinetyNineGreedyOkWSKtwenty}{214}
\newcommand{\mNinetyNineGreedyOkXYKtwenty}{2492}
\newcommand{\mNinetyNineMedKthirtytwo}{42\,638}
\newcommand{\mthreeRfive}{54.85}
\newcommand{\mthreeSector}{0.02}
\newcommand{\nBoot}{2000}
\newcommand{\nChanAll}{2\,116}
\newcommand{\nEthree}{300}
\newcommand{\nFeasKthirtytwo}{10\,518\,300}
\newcommand{\nFeasKtwelve}{495}
\newcommand{\nGreedyEvalKtwenty}{132}
\newcommand{\nrGreedyMetMax}{80}
\newcommand{\nrGreedyMetMin}{77}
\newcommand{\nrRstarEight}{76.0}
\newcommand{\nrRstarOne}{56.0}
\newcommand{\pBoundKthirtytwo}{7}
\newcommand{\pcOptRfiveKtwentyfour}{79.6}
\newcommand{\pcOptSectorKtwentyfour}{100.0}
\newcommand{\profGammaCurrent}{\ensuremath{6.8\times10^{3}}}
\newcommand{\profGammaProj}{\ensuremath{3.3\times10^{1}}}
\newcommand{\quboMetMax}{26}
\newcommand{\rerankGainKtwenty}{5.7}
\newcommand{\reselectCIhiKtwenty}{4.22}
\newcommand{\reselectCIloKtwenty}{0.89}
\newcommand{\rhoBarRfiveKtwentyfour}{0.405}
\newcommand{\rhoBarSectorKtwentyfour}{0.054}
\newcommand{\routingFactorKtwenty}{2.9}
\newcommand{\rtwoFez}{\ensuremath{3.9\times10^{-3}}}
\newcommand{\rtwoStarAAKtwenty}{\ensuremath{1.6\times10^{-3}}}
\newcommand{\rtwoStarHHKtwenty}{\ensuremath{6.0\times10^{-4}}}
\newcommand{\rtwoStarWSHHKtwenty}{\ensuremath{3.7\times10^{-3}}}
\newcommand{\rtwoStarWSvsWsclKAA}{\ensuremath{6.8\times10^{-4}}}
\newcommand{\rtwoStarWSvsWsclKHH}{\ensuremath{1.8\times10^{-4}}}
\newcommand{\shotGainOne}{1.44}
\newcommand{\shotsPedCurrentKtwenty}{11}
\newcommand{\shotsPedIdealKtwenty}{547}
\newcommand{\shotsVehIdealKtwenty}{2}
\newcommand{\tabuIoneMetKtwenty}{86}
\newcommand{\tabuIoneTimeKtwenty}{0.86}
\newcommand{\tabuIsixteenMetKtwenty}{100}
\newcommand{\tabuMissEthree}{2}
\newcommand{\tabuMissTargetAll}{2}
\newcommand{\tabuTimeKthirtytwo}{37}
\newcommand{\tabuWorstAll}{95.4}
\newcommand{\tauStarKtwentyNeight}{504\,ns}
\newcommand{\tauStarMax}{1.6\,\ensuremath{\mu}s}
\newcommand{\tauStarMin}{8.8\,ns}
\newcommand{\tauWSIdealKtwenty}{17\,\ensuremath{\mu}s}
\newcommand{\tcPedMs}{3.0}
\newcommand{\tcVehUs}{151}
\newcommand{\transferRetention}{91}
\newcommand{\tshotSchedDevMax}{20}
\newcommand{\tshotSchedDevMedian}{2}
\newcommand{\tshotSchedN}{495}
\newcommand{\ttsCurrentMinKtwenty}{369}
\newcommand{\ttsFixKtwenty}{4.8\,ms}
\newcommand{\ttsVbsKtwenty}{453\,\ensuremath{\mu}s}
\newcommand{\ttsWSIdealKtwenty}{7.2\,ms}
\newcommand{\usefulRtwoMax}{\ensuremath{1.3\times10^{-4}}}
\newcommand{\usefulTauMax}{1.8\,\ensuremath{\mu}s}
\newcommand{\whiteNoiseBoErr}{3.7}
\newcommand{\whiteNoiseFactor}{1.8}
\newcommand{\wsAmpOverWsclMax}{1.3}
\newcommand{\wsAmpOverWsclMin}{0.9}
\newcommand{\wsDepths}{$p=6$ at $K=16$ and $p=8$ elsewhere}
\newcommand{\wsMNinetyNineKtwenty}{345}
\newcommand{\wsclMNinetyNineKtwenty}{1126}
\newcommand{\wsclMaxGapKsweep}{0.25}
\newcommand{\xfitMissesKtwenty}{1}
\newcommand{\xfitMissesKtwentyfour}{0}
\newcommand{\xfitPooledKtwenty}{1.44}
\newcommand{\xfitPooledKtwentyfour}{5.20}
\newcommand{\xyFRfiveKtwentyfour}{79.7}
\newcommand{\xyGapCrowdRR}{4.1}
\newcommand{\xyRRRfiveKtwentyfour}{95.9}
\newcommand{\zeroCircXYEthreeMin}{1.19}

\usepackage{placeins}
\begin{document}
\bstctlcite{IEEEexample:BSTcontrol}

\title{Time-to-Solution Analysis of QAOA-Based User Scheduling for Multi-Antenna Users in mmWave Hybrid Beamforming}

\author{Thuan Van Le, Nam Van Dinh, and Ngoc-Thanh Nguyen
    \thanks{T. V. Le, N. V. Dinh and N.-T. Nguyen are with the Faculty of Electrical and Electronic Engineering, Phenikaa School of Engineering, Phenikaa University, Hanoi 12116, Vietnam (e-mails: thuan.levan@phenikaa-uni.edu.vn; nam.dinhvan@phenikaa-uni.edu.vn; thanh.nguyenngoc@phenikaa-uni.edu.vn). (\textit{Corresponding author: Thuan Van Le}).}
    }

\maketitle

\begin{abstract}
Millimeter-wave hybrid beamforming requires user scheduling within a limited channel coherence time. We study whether the quantum approximate optimization algorithm (QAOA) can accelerate scheduling for multi-antenna users with fixed analog combiners. Two pairwise matrices determine the exact sum-rate of each schedule. For zero forcing under weak inter-user coupling, we show that the first possible nonzero error term of a quadratic encoding comes from three-user interactions. We derive necessary conditions on gate errors and sample budgets and compare the resulting schedules with the exhaustive optimum for up to 32 users. At 20 users, greedy selection attains \etaGreedyKtwenty\,\% of the optimal sum-rate on average and comes within 1\,\% of the optimum on \greedyMetKtwenty\,\% of 50 tested channels. Within the pedestrian coherence time, a truncated tabu search meets this target with probability \bestPedCKtwenty\,\%, against \bestPedQKtwenty\,\% for the best QAOA variant on a modeled noise-free all-to-all processor. The median per-channel time-to-solution ratio of warm-started QAOA to the selected classical procedure is \gammaWSAtKtwenty\ at 20 users, with a 95\,\% bootstrap interval of $[\gammaWSCIloKtwenty,\gammaWSCIhiKtwenty]$, and \gammaWSAtKtwentyfour\ at 24 users.
\end{abstract}

\begin{IEEEkeywords}
Hybrid beamforming, millimeter-wave communications, user scheduling, quantum approximate optimization algorithm, time-to-solution.
\end{IEEEkeywords}

\section{Introduction}
\IEEEPARstart{M}{illimeter-wave} (mmWave) multi-user multiple-input multiple-output (MIMO) systems rely on hybrid beamforming (HBF) to serve several users with far fewer radio-frequency (RF) chains than antennas~\cite{6515173,7400949,6717211}. In the 3GPP evaluations at 30\,GHz, a user device has up to 32 antenna elements~\cite{3gpp38802}, and a user with one RF chain receives one data stream through an analog combiner~\cite{7160780,8599167}. Because every RF chain of the base station (BS) carries one stream, the BS must decide in every scheduling interval which $\Nrf$ of its $K$ candidate users to serve~\cite{7160780,6928432}. The decision is a combinatorial problem with $\binom{K}{\Nrf}$ candidate sets, whose sum-rate depends on the joint interference among the selected users, and it has to be taken within the channel coherence time. A scheduler is therefore judged by two quantities, namely how close its schedule is to the optimal sum-rate on every channel realization and how long it needs to find it.

\begin{table*}[t]
\centering
\caption{Comparison With Representative Quantum-Optimization Studies of Wireless Problems}
\label{tab:related}
\renewcommand{\arraystretch}{1.15}
\setlength{\tabcolsep}{2.0pt}
\scriptsize
\noindent\resizebox{\dimexpr\linewidth-4pt\relax}{!}{%
\begin{tabular}{
|>{\centering\arraybackslash}p{1.35cm}
|>{\centering\arraybackslash}p{2.55cm}
|>{\centering\arraybackslash}p{2.12cm}
|>{\centering\arraybackslash}p{1.45cm}
|>{\centering\arraybackslash}p{1.60cm}
|>{\centering\arraybackslash}p{2.15cm}
|>{\centering\arraybackslash}p{1.60cm}
|>{\centering\arraybackslash}p{2.10cm}|}
\hline
\rule[-0.9ex]{0pt}{7.4ex}
\textbf{Work} &
\shortstack{\textbf{Wireless}\\\textbf{problem}} &
\shortstack{\textbf{Quantum}\\\textbf{solver}} &
\shortstack{\textbf{Encoding}\\\textbf{fidelity}} &
\shortstack{\textbf{Shot-matched}\\\textbf{random}} &
\shortstack{\textbf{TTS}\\\textbf{scope}} &
\textbf{Noise} &
\shortstack{\textbf{Usefulness}\\\textbf{regimes}} \\
\hhline{|=|=|=|=|=|=|=|=|}
\cite{kim2019leveraging}
& MIMO detection
& QA (D-Wave)
& ---
& \texttimes
& anneal time only
& hardware
& deadline-based \\
\hline
\cite{9803257}
& MIMO detection
& QAOA
& ---
& \texttimes
& \texttimes
& \texttimes
& \texttimes \\
\hline
\cite{11184191}
& quantized precoding
& QAOA, WS-QAOA
& \texttimes
& \texttimes
& gate count only
& noisy backend
& complexity-based \\
\hline
\cite{paul2026efficient}
& 1-bit RIS phases
& linear-ramp QAOA
& \texttimes
& \texttimes
& firmware time
& hardware
& \texttimes \\
\hline
\cite{volpe2024quantum}
& joint-transmission users
& QA, SA
& \texttimes
& \texttimes
& wall clock
& hardware
& \texttimes \\
\hline
\cite{min2026subspace}
& channel allocation
& Dicke/XY QAOA
& \texttimes
& \texttimes
& \texttimes
& depolarizing
& \texttimes \\
\hline
\cite{apilo2026qubo}
& MIMO scheduling
& SA, SQA on QUBO
& \texttimes
& \texttimes
& \texttimes
& \texttimes
& value of optimality \\
\hhline{|=|=|=|=|=|=|=|=|}
\textbf{This work}
& \textbf{HBF user scheduling}
& \textbf{P-, XY-, WS-QAOA}
& \checkmark
& \checkmark
& \checkmark
& checked model
& \checkmark \\
\hline
\end{tabular}%
}%
\vspace{2pt}
\parbox{\linewidth}{\scriptsize
QA: quantum annealing; SA: simulated annealing;
SQA: simulated quantum annealing;
RIS: reconfigurable intelligent surface;
P-, XY-, WS-QAOA: penalty, XY-mixer, and
warm-started QAOA, respectively;
\texttimes: not reported;
---: not applicable.
}
\end{table*}

Practical schedulers rely on greedy or semi-orthogonal user selection (SUS)~\cite{1603708,1510992}, on bitmask dynamic programming that assigns users to fixed per-stream beams~\cite{10296924,11594390}, or on tabu search over users and analog beams~\cite{11502553}. Greedy selection on the exact sum-rate is near-optimal on average for zero-forcing downlinks~\cite{1510992}. For multi-antenna users, an analog combiner was selected by each user through beam training in~\cite{7160780}, where the BS applies zero-forcing to the resulting effective channels of a fixed set of users. Beam training with beam allocation was developed in~\cite{8599167} for users with one RF chain, and channel estimation and precoding on such effective channels were studied in~\cite{7914742}. For a fixed hybrid precoding architecture, we ask how often a scheduler comes close to the exhaustive optimum on individual channels, and whether it does so within the coherence time.

Quantum optimization has been proposed as a route to such problems~\cite{preskill2018quantum,abbas2024challenges}. The quantum approximate optimization algorithm (QAOA)~\cite{farhi2014qaoa} and its constraint-preserving generalization~\cite{hadfield2019quantum,wang2020xy} act on Ising and quadratic unconstrained binary optimization (QUBO) models~\cite{lucas2014ising}, which quantum annealing (QA) also solves. Wireless applications now include MIMO detection~\cite{kim2019leveraging,9803257}, quantized and reconfigurable-surface beamforming~\cite{11184191,paul2026efficient}, channel and user assignment~\cite{min2026subspace,volpe2024quantum,apilo2026qubo}, and multi-user MIMO user scheduling~\cite{11091499}, as surveyed in~\cite{10758641}.

Whether such solvers are useful depends on a comparison that most of these studies do not make. Usefulness requires a solution of comparable quality in less time than a strong classical alternative, as measured by time-to-solution (TTS)~\cite{ronnow2014defining}. Our modeled TTS excludes the queue, compilation, and job-submission delays of the quantum processing unit (QPU)~\cite{lykov2023sampling,babbush2021focus,11278576}. In most of the representative studies of Table~\ref{tab:related}, quality is reported on small instances against exhaustive search and one or two heuristics, and timing, where reported, is an anneal, firmware, simulator, or wall-clock time. Random baselines matched to the number of shots, that is, of circuit runs, and the fidelity of the QUBO to the physical objective are rarely reported. The closest studies treat variational scheduling of broadband multi-user MIMO over time-frequency resources~\cite{11091499} and QUBO formulations of downlink scheduling with an analysis of when optimal scheduling pays off~\cite{apilo2026qubo}. Processing deadlines were considered for detection by QA~\cite{kim2019leveraging}. Our problem differs in its objective, the exact HBF sum-rate of multi-antenna users, and in its criterion, which joins the encoding error, noise, QPU timing, and the channel coherence time.

This paper studies the scheduling of multi-antenna users in mmWave HBF with the exact sum-rate as the objective, and evaluates whether a QAOA-based scheduler finds a near-optimal schedule in less time than classical schedulers. The main contributions are as follows.
\begin{itemize}
\item We formulate the scheduling of $K$ users with $N_r$ antennas and fixed analog combiners as cardinality-constrained user selection, and we show that the exact HBF sum-rate of every schedule follows from two $K\times K$ matrices for any $N_r$, which allows us to benchmark each scheduler against exhaustive search for up to 32 users. We encode the problem as a physics-consistent QUBO (PC-QUBO) whose coefficients are exact one- and two-user rates. We prove that the encoding is exact when the coupled users of a schedule form components of at most two users, and that, for zero forcing and weak inter-user coupling, its first possible nonzero error term is of the third order and carried by triangles of mutually coupled users.
\item We design a QAOA scheduler that runs one circuit per scheduling decision, with a Dicke initial state and an XY mixer that keep every noiseless shot feasible, angles trained offline and transferred unchanged, and exact re-ranking of the samples. We derive its two-qubit gate count and a necessary upper bound of order $\mathcal{O}(\ln\binom{K}{N}/(pK^2))$ on the two-qubit depolarizing probability that a circuit of depth $p$ tolerates under the stated compilation and white-noise assumptions.
\item We develop a usefulness framework that combines exact quality ratios, the TTS with measured classical costs and QPU timing modeled from transpiled circuits, a white-noise model checked against density-matrix simulation, and the channel coherence time. It keeps median-case TTS apart from channel coverage and the real-time deadline. Closed-form conditions state when noisy QAOA beats shot-matched random sampling, and necessary sample-budget conditions limit the number of samples with which it can outpace greedy selection at any shot duration.
\item We compare fixed-budget reliability and modeled TTS against classical scheduling with up to 32 users. At $K=20$, greedy selection meets the 1\,\% target on \greedyMetKtwenty\,\% of the tested channels, and one additional swap raises this share to \tabuIoneMetKtwenty\,\%. A comparison under the pedestrian coherence time, with every budget fixed before the channel is evaluated, gives a joint success of \bestPedCKtwenty\,\% for the best classical procedure and \bestPedQKtwenty\,\% for the best QAOA variant on a noise-free all-to-all QPU.
\end{itemize}
\begin{figure*}[t]
\centering
\includegraphics[width=\textwidth]{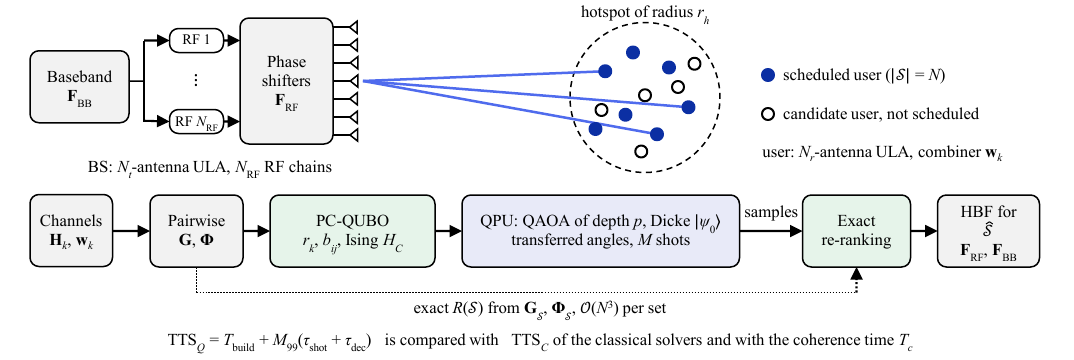}
\caption{System model and the QAOA-based scheduling pipeline: a crowded hotspot of multi-antenna users served by a hybrid beamforming BS, the physics-consistent QUBO built from exact one- and two-user rates, QAOA with transferred angles, and exact re-ranking of the sampled sets. The Dicke initial state belongs to the illustrated variant \XYQ, and $N_{\rm circ}T_{\rm job}=0$.}
\label{fig:system}
\end{figure*}

\emph{Notation:} Scalars are denoted by italic letters, vectors by bold lower-case letters, and matrices by bold upper-case letters. $(\cdot)^T$ and $(\cdot)^H$ denote the transpose and conjugate transpose, $\|\cdot\|$ and $\|\cdot\|_F$ the Euclidean and Frobenius norms, $|\cS|$ the cardinality of a set, $\binom{K}{N}$ the binomial coefficient, $\mathbb{E}[\cdot]$ the expectation, $[\mathbf{A}]_{ij}$ the $(i,j)$ entry of $\mathbf{A}$, $\mathbf{A}_{\cS}$ the rows of $\mathbf{A}$ indexed by $\cS$ (and also the columns when $\mathbf{A}$ is a $K\times K$ user matrix), and $X_k$, $Y_k$, $Z_k$ the Pauli operators on qubit $k$.

\section{System Model}\label{sec:system}

We consider the downlink of a multi-user mmWave MIMO system, where a BS equipped with a uniform linear array (ULA) of $N_t$ antennas and $\Nrf$ RF chains serves multi-antenna users through HBF, as shown in Fig.~\ref{fig:system}. Each user has a ULA of $N_r$ antennas and one RF chain, and it receives one data stream through an analog combiner~\cite{7160780,8599167,7914742}. User arrays of up to 32 elements are assumed in the 3GPP evaluations at 30\,GHz~\cite{3gpp38802}. The set of candidate users is $\cK=\{1,\dots,K\}$ with $K>\Nrf$, and every RF chain carries one data stream, so at most $\Nrf$ users are served in a scheduling interval. Following the full-utilization convention of HBF user scheduling~\cite{7160780}, exactly $N=\Nrf$ users are scheduled, and the scheduled set is denoted by $\cS\subseteq\cK$ with $|\cS|=N$.

\subsection{Channel Model}
The channel between the BS and user $k$ follows the clustered Saleh--Valenzuela model with a line-of-sight (LoS) ray~\cite{6717211,3gpp38901}, and is expressed as
\begin{align}
\bH_k=\sqrt{\beta_k}\Big(&\sqrt{\tfrac{\kappa_k}{1+\kappa_k}}\sqrt{N_tN_r}\,e^{j\psi_k}\ba_{N_r}(\varphi_{k,0})\ba_{N_t}^H(\phi_k)\nonumber\\
&+\sqrt{\tfrac{N_tN_r}{(1+\kappa_k)L}}\sum_{c,\ell}\alpha_{k,c,\ell}\,\ba_{N_r}(\varphi_{k,c,\ell})\ba_{N_t}^H(\theta_{k,c,\ell})\Big),\label{eq:channel}
\end{align}
where $\bH_k\in\mathbb{C}^{N_r\times N_t}$, $\beta_k$ denotes the large-scale gain, $\kappa_k$ the Rician factor, $\psi_k$ a uniformly distributed LoS phase, $\phi_k$ the azimuth of user $k$ at the BS, $\varphi_{k,0}$ the arrival angle of the LoS ray at the user, $N_c$ the number of non-LoS clusters, $N_{\rm ray}$ the number of rays per cluster, $L=N_cN_{\rm ray}$ (the sum runs over $c=1,\dots,N_c$ and $\ell=1,\dots,N_{\rm ray}$), $\alpha_{k,c,\ell}\sim\mathcal{CN}(0,\sigma_c^2)$ the complex gain of ray $\ell$ in cluster $c$, and $\theta_{k,c,\ell}$ and $\varphi_{k,c,\ell}$ its angles of departure and arrival, respectively. The response of a ULA with $n$ antennas and half-wavelength spacing is given by
\begin{equation}
\ba_n(\theta)=\tfrac{1}{\sqrt{n}}\big[1,e^{j\pi\sin\theta},\dots,e^{j\pi(n-1)\sin\theta}\big]^{T}.
\end{equation}
At the BS, the first cluster is centered at $\phi_k$ (local scattering around the user), the other clusters at angles drawn uniformly over the sector, and the ray angles are Laplacian around the cluster angles. The orientation of a user array is random, so $\varphi_{k,0}$ and the arrival angles of the clusters are uniform over $[-\pi,\pi)$, with Laplacian ray offsets around them~\cite{3gpp38901}. The cluster powers decay geometrically with the cluster index and satisfy $\sum_c N_{\rm ray}\sigma_c^2=L$, so that $\mathbb{E}\|\bH_k\|_F^2=N_tN_r\beta_k$ and every receive antenna sees the average power $N_t\beta_k$. We approximate the three-dimensional link distance by the horizontal BS--user distance in a simplified 3GPP urban-microcell LoS path-loss model with log-normal shadowing~\cite{3gpp38901}. The reference signal-to-noise ratio (SNR) per receive antenna is $\rho=P\beta(d_{\rm ref})/\sigma^2$, where $P$ is the total transmit power, $\sigma^2$ the noise power, and $d_{\rm ref}$ the reference distance.

User crowding is the physical parameter that shapes the combinatorial structure of the scheduling problem. The users are dropped uniformly in a hotspot disc of radius $r_h$ whose center lies at distance $d_h$ from the BS. A small $r_h$ places many users inside one analog beamwidth (about $2/N_t$ in the sine domain), and the sector drop represents dispersed users.

\subsection{Receive Combining and Effective Channel}
User $k$ combines the signals of its $N_r$ antennas with a phase-only vector $\bw_k\in\mathbb{C}^{N_r}$, which it designs from its own channel before the BS schedules, e.g., by beam training~\cite{7160780,8599167}. The combiner therefore does not depend on which other users are scheduled. We match it to the phases of the dominant left singular vector $\bu_k$ of $\bH_k$, which is written as
\begin{equation}
\bw_k=\tfrac{1}{\sqrt{N_r}}e^{j\angle\bu_k},\label{eq:combiner}
\end{equation}
where $\angle(\cdot)$ is applied entrywise. For a transmitted signal $\bx$, the combined signal of user $k$ is expressed as
\begin{equation}
y_k=\bw_k^H(\bH_k\bx+\bn_k)=\bh_k^H\bx+n_k,\label{eq:effective}
\end{equation}
where $\bn_k\sim\mathcal{CN}(\mathbf{0},\sigma^2\bI_{N_r})$ is the receiver noise, $\bh_k=\bH_k^H\bw_k\in\mathbb{C}^{N_t}$ is the effective channel of user $k$, and $n_k=\bw_k^H\bn_k\sim\mathcal{CN}(0,\sigma^2)$ because $\|\bw_k\|=1$. The BS therefore sees user $k$ through the vector $\bh_k$, and it is assumed to know the effective channels of all $K$ candidate users, i.e., $K$ vectors instead of $K$ matrices. A single-antenna user is the special case $N_r=1$ and $\bw_k=1$. The unconstrained combiner $\bw_k=\bu_k$ is used as a robustness check.

\subsection{Hybrid Beamforming and Sum-Rate}
The channel is narrowband and constant within one coherence time, and the BS knows the effective channels of all $K$ users, whose acquisition is common to every scheduler and excluded from the run times. For a scheduled set $\cS$, the BS transmits $\bx=\sqrt{p_u}\,\bF_{\rf}\bF_{\BB}\,\bs$, where $\bF_{\rf}\in\mathbb{C}^{N_t\times N}$ is the analog precoder with constant-modulus entries $|[\bF_{\rf}]_{m,n}|=1/\sqrt{N_t}$, $\bF_{\BB}\in\mathbb{C}^{N\times N}$ is the baseband precoder, $\bs\sim\mathcal{CN}(\mathbf{0},\bI_N)$ contains the data symbols, and $p_u=P/N$ is the power per scheduled user. The columns of $\bF_{\rf}\bF_{\BB}$ have unit norm, so $\|\bF_{\rf}\bF_{\BB}\|_F^2=N$ and the total transmit power equals $P$. The analog beam of user $k$ matches the phases of its effective channel~\cite{6928432}, which is written as
\begin{equation}
\bfv_k=\tfrac{1}{\sqrt{N_t}}e^{j\angle\bh_k},\label{eq:analog}
\end{equation}
and $\bF_{\rf}=[\bfv_k]_{k\in\cS}$. Let $\bG_{\cS}=\bH_{\cS}\bF_{\rf}$ denote the effective channel of the scheduled set. When $\bG_{\cS}$ is invertible, the baseband precoder is the column-normalized zero-forcing (ZF) solution $\bF_{\BB}=\bG_{\cS}^{-1}\boldsymbol{\Lambda}$, where $\bH_{\cS}$ stacks $\bh_k^H$ for $k\in\cS$, and the diagonal matrix $\boldsymbol{\Lambda}$ enforces the unit column norms. By \eqref{eq:effective}, user $k\in\cS$ receives $y_k=\sqrt{p_u}\,\bh_k^H\bF_{\rf}\bF_{\BB}\,\bs+n_k$, and its signal-to-interference-plus-noise ratio (SINR) is expressed as
\begin{equation}
\mathrm{SINR}_k(\cS)=\frac{p_u\,|\bh_k^H\bF_{\rf}\bfv_{\BB,k}|^2}{\sigma^2+p_u\sum_{j\in\cS\setminus\{k\}}|\bh_k^H\bF_{\rf}\bfv_{\BB,j}|^2},\label{eq:sinr}
\end{equation}
where $\bfv_{\BB,j}$ is the column of $\bF_{\BB}$ that serves user $j$. The sum-rate of the scheduled set is defined as
\begin{equation}
R(\cS)=\sum_{k\in\cS}\log_2\big(1+\mathrm{SINR}_k(\cS)\big).\label{eq:rate}
\end{equation}
With ZF, the interference terms vanish and $\mathrm{SINR}_k(\cS)=p_u/(\sigma^2[\bW_{\cS}^H\bPhi_{\cS}\bW_{\cS}]_{kk})$ with $\bW_{\cS}=\bG_{\cS}^{-1}$ and $\bPhi_{\cS}=\bF_{\rf}^H\bF_{\rf}$. The same model with the regularized baseband precoder $\bF_{\BB}=(\bG_{\cS}^H\bG_{\cS}+\tfrac{\sigma^2}{p_u}\bPhi_{\cS})^{-1}\bG_{\cS}^H\boldsymbol{\Lambda}$, denoted minimum mean-square error (MMSE), is used as a robustness check. A second check replaces \eqref{eq:analog} by the strongest beam $q_k$ of each user in a twice-oversampled discrete Fourier transform (DFT) codebook. Two users with the same beam make the analog precoder rank deficient, so for ZF and MMSE alike the DFT-codebook optimum is computed over the set $\mathcal{F}_{\rm DFT}$ of schedules with distinct beams, other schedules get zero utility, and channels with $\mathcal{F}_{\rm DFT}=\emptyset$ are excluded.

\begin{remark}\label{rem:reduction}
Because every combiner in \eqref{eq:combiner} and every analog beam in \eqref{eq:analog} depends only on its own user, the SINRs and the sum-rate depend on the channel only through two $K\times K$ matrices computed once per realization, $\bG=[\bh_i^H\bfv_k]_{i,k\in\cK}$ and $\bPhi=[\bfv_i^H\bfv_k]_{i,k\in\cK}$. The exact sum-rate of any set $\cS$ follows from the $N\times N$ submatrices $\bG_{\cS}$ and $\bPhi_{\cS}$ in $\mathcal{O}(N^3)$ operations, independently of $N_t$, which keeps the exhaustive optimum over all $\binom{K}{N}$ sets computable for every problem size studied here. The analysis of Sections~\ref{sec:problem}--\ref{sec:framework} uses the channel only through $\bG$ and $\bPhi$, so it holds for every $N_r$ and for every combiner that is fixed before scheduling.
\end{remark}

\section{User Scheduling Problem}\label{sec:problem}
Let $x_{k,r}\in\{0,1\}$ indicate that user $k$ is assigned to RF chain $r\in\{1,\dots,\Nrf\}$. The assignment problem is formulated as follows:
\begin{subequations}\label{eq:p1}
\begin{align}
\max_{\{x_{k,r}\}}\quad & R\big(\cS(\bx)\big)\label{eq:p1obj}\\
\text{s.t.}\quad & \textstyle\sum_{k\in\cK}x_{k,r}=1,\quad r=1,\dots,\Nrf,\label{eq:p1chain}\\
& \textstyle\sum_{r=1}^{\Nrf}x_{k,r}\le 1,\quad k\in\cK,\label{eq:p1user}
\end{align}
\end{subequations}
where $\cS(\bx)=\{k:\sum_r x_{k,r}=1\}$. Constraint~\eqref{eq:p1chain} keeps every RF chain busy and \eqref{eq:p1user} forbids a user from occupying two RF chains.

\begin{lemma}\label{lem:reduction}
With identical RF chains and the per-user analog beams of \eqref{eq:analog}, the objective of \eqref{eq:p1} depends on $\bx$ only through $\cS(\bx)$, and \eqref{eq:p1} is equivalent to the user-selection problem
\begin{equation}
\max_{\cS\subseteq\cK,\ |\cS|=N}\ R(\cS).\label{eq:p2}
\end{equation}
\end{lemma}
\begin{IEEEproof}
Permuting the RF chains permutes the columns of $\bF_{\rf}$ and, with them, the rows and columns of $\bG_{\cS}$ and $\bPhi_{\cS}$. The ZF and MMSE precoders permute accordingly, and the multiset of SINR values in \eqref{eq:sinr} is unchanged.
\end{IEEEproof}

Problem~\eqref{eq:p2} has $\binom{K}{N}$ feasible points, and its optimal value $\Rstar=\max_{|\cS|=N}R(\cS)$ is the physical optimum. Its reduced binary encoding uses $K$ variables, $x_k=1$ if $k\in\cS$ and $x_k=0$ otherwise, with $\sum_kx_k=N$, whereas a literal encoding of \eqref{eq:p1} uses $K\Nrf$ variables and inherits the $N!$-fold symmetry. Lemma~\ref{lem:reduction} relies on analog beams that follow their users. With fixed per-stream beams, as in opportunistic HBF, the RF-chain index changes the SINR, and stream-indexed schedulers such as bitmask dynamic programming~\cite{10296924,11594390} apply instead.

\section{Physics-Consistent QUBO Encoding}\label{sec:qubo}
\subsection{Pairwise Truncation of the Sum-Rate}
Every set function admits the M\"obius expansion
\begin{equation}
R(\cS)=\sum_{\cT\subseteq\cS}m(\cT),\ m(\cT)=\sum_{\mathcal{U}\subseteq\cT}(-1)^{|\cT|-|\mathcal{U}|}R(\mathcal{U}),\label{eq:mobius}
\end{equation}
where $m(\cT)$ is the interaction of the users in $\cT$ and $R(\emptyset)=0$. All rates in \eqref{eq:mobius} use the per-user power $p_u=P/N$ of the final schedule. Truncating \eqref{eq:mobius} after the pairs yields the physics-consistent quadratic surrogate (PC-QUBO), which is expressed as
\begin{equation}
f(\cS)=\sum_{k\in\cS}r_k-\sum_{\{i,j\}\subseteq\cS}b_{ij},\label{eq:pcqubo}
\end{equation}
where $r_k=R(\{k\})$ and $b_{ij}=r_i+r_j-R(\{i,j\})$. The coefficients are exact one- and two-user HBF rates in bit/s/Hz, so $f(\cS)=R(\cS)$ for $|\cS|\le2$, and they cost $K+K(K-1)/2$ evaluations of \eqref{eq:rate}. 
In the DFT-codebook check only, the zero-utility convention gives $R(\{i,j\})=0$ and hence $b_{ij}=r_i+r_j$ when $q_i=q_j$.

To characterize the truncation error, we define the coupling graph $\cG$ on $\cK$ with an edge between users $i$ and $j$ whenever $[\bG]_{ij}$, $[\bG]_{ji}$, or $[\bPhi]_{ij}$ is nonzero. A set $\cT$ is connected if the subgraph of $\cG$ induced by $\cT$ is connected.

\begin{proposition}\label{prop:exact}
Assume that the ZF or MMSE precoder is well defined on every nonempty subset of $\cS$ and that the rate is evaluated without the zero-utility convention of the DFT-codebook check. At any SNR, $m(\cT)=0$ whenever the subgraph of $\cG$ induced by $\cT\subseteq\cS$ is disconnected. Consequently,
\begin{equation}
R(\cS)-f(\cS)=\sum_{\cT\subseteq\cS,\ |\cT|\ge3,\ \cT\ \text{connected}}m(\cT),\label{eq:error}
\end{equation}
and $f(\cS)=R(\cS)$ whenever every connected component of the subgraph induced by $\cS$ contains at most two users.
\end{proposition}
\begin{IEEEproof}
If $\cT=\mathcal{A}\cup\mathcal{B}$ with no edge between $\mathcal{A}$ and $\mathcal{B}$, then for every $\mathcal{U}\subseteq\cT$ the matrices $\bG_{\mathcal{U}}$ and $\bPhi_{\mathcal{U}}$ are block diagonal with blocks $\mathcal{U}\cap\mathcal{A}$ and $\mathcal{U}\cap\mathcal{B}$. The ZF inverse, the MMSE solution, the column normalization and the effective channel inherit this structure, so $R(\mathcal{U})=g(\mathcal{U}\cap\mathcal{A})+h(\mathcal{U}\cap\mathcal{B})$ for two set functions $g$ and $h$. Inserting this decomposition into \eqref{eq:mobius} gives
\begin{align*}
&\sum_{\mathcal{U}\subseteq\cT}(-1)^{|\cT\setminus\mathcal{U}|}g(\mathcal{U}\cap\mathcal{A})\\
&\quad=\sum_{\mathcal{U}_A\subseteq\mathcal{A}}(-1)^{|\mathcal{A}\setminus\mathcal{U}_A|}g(\mathcal{U}_A)\sum_{\mathcal{U}_B\subseteq\mathcal{B}}(-1)^{|\mathcal{B}\setminus\mathcal{U}_B|}=0
\end{align*}
for $\mathcal{B}\neq\emptyset$, because the inner sum vanishes. The same holds for $h$, hence $m(\cT)=0$. Equation~\eqref{eq:error} then follows from \eqref{eq:mobius} and \eqref{eq:pcqubo}, and the last statement holds because every connected subset of such an $\cS$ has at most two users.
\end{IEEEproof}

Proposition~\ref{prop:exact} locates the truncation error of the PC-QUBO in connected groups of at least three users, which a crowd creates. The matrices $\bG$ and $\bPhi$ of a real channel are dense, however, so the exactness condition holds only approximately, and the next result quantifies the error for weak but nonzero coupling. Let $\bD$ denote the diagonal part of $\bG$, whose entries $[\bG]_{kk}=\|\bh_k\|_1/\sqrt{N_t}$ are positive by \eqref{eq:analog}. With $\bDelta=\bD^{-1}\bG-\bI$ and $\bOmega=\bPhi-\bI$ taken from the actual channel, we consider the family
\begin{equation}
\bG(\zeta)=\bD(\bI+\zeta\bDelta),\ \bPhi(\zeta)=\bI+\zeta\bOmega,\label{eq:coupling}
\end{equation}
where $\bDelta$ and $\bOmega$ have zero diagonals, $[\bDelta]_{ij}=[\bG]_{ij}/[\bG]_{ii}$ is the gain of the beam of user $j$ at user $i$ relative to the matched gain of user $i$, $[\bOmega]_{ij}=[\bPhi]_{ij}$ is the correlation of the beams of users $i$ and $j$, and the coupling strength $\zeta$ equals one for the actual channel.

\begin{theorem}\label{thm:order}
For the family \eqref{eq:coupling}, the ZF precoder, and any SNR, every interaction $m(\cT)$ in \eqref{eq:mobius} with $|\cT|\ge2$ is an analytic function of $\zeta$ near $\zeta=0$ with $m(\cT)=\mathcal{O}(\zeta^{|\cT|})$ as $\zeta\to0$. Consequently, the truncation error is expressed as
\begin{equation}
R(\cS)-f(\cS)=\zeta^3\sum_{\cT\subseteq\cS,\ |\cT|=3}\mu_{\cT}+\mathcal{O}(\zeta^4),\label{eq:order}
\end{equation}
where $\mu_{\cT}=-\frac{1}{\ln2}\sum_{k\in\cT}\frac{\xi_k}{1+\xi_k}[\bM_{\cT}]_{kk}$, $\xi_k=p_u[\bG]_{kk}^2/\sigma^2$ is the single-user SNR of user $k$, and
\begin{align}
\bM_{\cT}=\;&\bOmega\bDelta^2+\bDelta^H\bOmega\bDelta+(\bDelta^H)^2\bOmega\nonumber\\
&-\bDelta^3-\bDelta^H\bDelta^2-(\bDelta^H)^2\bDelta-(\bDelta^H)^3\label{eq:mthree}
\end{align}
is evaluated with the submatrices of $\bDelta$ and $\bOmega$ on $\cT$. Every term of $\mu_{\cT}$ contains one coupling entry per pair of users in $\cT$, so $\mu_{\cT}=0$ unless $\cT$ is a triangle of $\cG$.
\end{theorem}
\begin{IEEEproof}
For a set $\mathcal{U}$, the Neumann series $\bG_{\mathcal{U}}^{-1}=\sum_{n\ge0}(-\zeta\bDelta_{\mathcal{U}})^n\bD_{\mathcal{U}}^{-1}$ converges for small $\zeta$, and the ZF expression after \eqref{eq:rate} yields $[\bW_{\mathcal{U}}^H\bPhi_{\mathcal{U}}\bW_{\mathcal{U}}]_{kk}=[\bG]_{kk}^{-2}(1+\delta_k(\mathcal{U}))$, i.e., $\mathrm{SINR}_k(\mathcal{U})=\xi_k/(1+\delta_k(\mathcal{U}))$. The coefficient of $\zeta^\ell$ in $\delta_k(\mathcal{U})$ is a sum of products of $\ell$ off-diagonal entries of $\bDelta$, $\bDelta^H$, and $\bOmega$ along closed walks of length $\ell$ that start and end at $k$ and visit only users in $\mathcal{U}$, and the coefficient of $\zeta^3$ is $[\bM_{\mathcal{U}}]_{kk}$. A closed walk that visits $v\ge2$ distinct users has at least $v$ steps, and no walk stays at $k$ because the diagonals vanish. The rate $\log_2(1+\xi_k/(1+\delta_k))$ of user $k$ is analytic for $|\delta_k|<1$, with derivative $-\xi_k/((1+\xi_k)\ln2)$ at $\delta_k=0$, so its expansion consists of products of such walks, whose total length is at least the number of distinct users they visit. For small $|\zeta|$, the same series with $\bDelta$ and $\bOmega$ replaced by their entrywise moduli converges, so the terms can be grouped by their set of visited users $\mathcal{V}$, which gives $R(\mathcal{U})=\sum_{\mathcal{V}\subseteq\mathcal{U}}\Psi(\mathcal{V})$ with $\Psi(\mathcal{V})=\mathcal{O}(\zeta^{|\mathcal{V}|})$ for $|\mathcal{V}|\ge2$. The uniqueness of the M\"obius expansion \eqref{eq:mobius} gives $m(\cT)=\Psi(\cT)$. For $|\cT|=3$, a product of two or more walks that together visit three users has order $\zeta^4$ or higher, so the term of order $\zeta^3$ is the linear term of the rates in $\delta_k$, which yields $\mu_{\cT}$, and a closed walk of length three through three users uses each of their pairs once. Inserting $m(\cT)$ into \eqref{eq:error} gives \eqref{eq:order}.
\end{IEEEproof}

By Theorem~\ref{thm:order}, the pair coefficients $b_{ij}=-m(\{i,j\})$ are $\mathcal{O}(\zeta^2)$, and the first possible nonzero term of the PC-QUBO error is of third order and carried by triangles of mutually coupled users. The expansion is local in $\zeta$. In a crowd, the coupling is strong, and Section~\ref{sec:results} measures the interactions of \eqref{eq:error} directly.

\subsection{Constraint Handling and Ising Form}
Two encodings of the cardinality constraint are used. The constrained form keeps $E(\bx)=-f(\bx)$ and relies on a mixer that never leaves the set $\sum_kx_k=N$. The penalty form is written as
\begin{align}
E_\lambda(\bx)&=-\sum_{k}r_kx_k+\sum_{i<j}b_{ij}x_ix_j+\lambda\Big(\sum_kx_k-N\Big)^2\nonumber\\
&=\bx^T\bQ\bx+C,\label{eq:penalty}
\end{align}
with $\bQ$ upper triangular, $Q_{kk}=-r_k+\lambda(1-2N)$, $Q_{ij}=b_{ij}+2\lambda$, and $C=\lambda N^2$.

\begin{lemma}\label{lem:penalty}
Let $b^-=\max\{0,-\min_{i,j}b_{ij}\}$ and let $\mathcal{J}_k$ collect the indices of the $N-1$ largest positive parts $b_{kj}^+=\max\{b_{kj},0\}$. If
\begin{equation}
\lambda>\lambda_{\rm s}=\max\Big\{\max_kr_k+Nb^-,\ \max_k\Big(\sum_{j\in\mathcal{J}_k}b^+_{kj}-r_k\Big)\Big\},\label{eq:lams}
\end{equation}
every minimizer of \eqref{eq:penalty} is feasible and maximizes $f$.
\end{lemma}
\begin{IEEEproof}
Removing one user from a set of $n>N$ users lowers $f$ by at most $\max_kr_k+(n-1)b^-$, so a set with $N+a$ users exceeds the best feasible value of $f$ by at most $a(\max_kr_k+Nb^-)+b^-a(a-1)/2$, which is smaller than the penalty $\lambda a^2$ under \eqref{eq:lams}. Adding one user to a set of fewer than $N$ users lowers $f$ by at most $\max_k(\sum_{j\in\mathcal{J}_k}b^+_{kj}-r_k)$, so a set with $N-a$ users exceeds the best feasible value by at most $a$ times this quantity, which is again smaller than $\lambda a^2$.
\end{IEEEproof}
Negative coefficients occur when the beam of one user helps the ZF stage of another, and \eqref{eq:lams} accounts for them.

The substitution $x_k=(1-z_k)/2$ with $z_k\in\{-1,+1\}$ maps either form to the Ising Hamiltonian $H_C=\sum_kh_kZ_k+\sum_{i<j}J_{ij}Z_iZ_j+C'$ with $J_{ij}=Q_{ij}/4$, $h_k=-Q_{kk}/2-\big(\sum_{j>k}Q_{kj}+\sum_{j<k}Q_{jk}\big)/4$, and $C'=C+\sum_kQ_{kk}/2+\sum_{i<j}Q_{ij}/4$~\cite{lucas2014ising}. Every pair of users is coupled in \eqref{eq:pcqubo}, so the cost layer contains $K(K-1)/2$ two-qubit rotations. Before entering the quantum circuit, $H_C$ is divided by the standard deviation $s_f$ of $f$ over uniformly random feasible sets, which has a closed form in $\{r_k\}$, $\{b_{ij}\}$, and the inclusion probabilities $\binom{K-m}{N-m}/\binom{K}{N}$, $m\le4$.

\section{QAOA-Based User Selection}\label{sec:qaoa}
\subsection{Ansatz Variants}
QAOA~\cite{farhi2014qaoa} with depth $p$ prepares the state
\begin{equation}
|\psi(\bgamma,\bbeta)\rangle=\prod_{l=1}^{p}e^{-j\beta_lH_M}e^{-j\gamma_lH_C}|\psi_0\rangle,\label{eq:qaoa}
\end{equation}
where $\bgamma=[\gamma_1,\dots,\gamma_p]$ and $\bbeta=[\beta_1,\dots,\beta_p]$ are the angles, $H_M$ is the mixer, and $|\psi_0\rangle$ is the initial state. One preparation and measurement of the circuit, called a shot, returns a bitstring that indicates a candidate set. Three variants of the circuit are studied, which differ in the cost Hamiltonian, the mixer, and the initial state. The penalty variant, \PQ, uses the penalty Hamiltonian \eqref{eq:penalty} with $\lambda=\lambda_{\rm s}$, the boundary of Lemma~\ref{lem:penalty} at which an infeasible minimizer can at most tie with the feasible optimum. Its mixer is the transverse field $H_M=-\sum_kX_k$, and its initial state is $|\psi_0\rangle=|+\rangle^{\otimes K}$. This mixer does not preserve the number of selected users, and the decoder discards infeasible shots.

The XY variant, \XYQ, keeps the cardinality constraint inside the circuit. Its cost is the constrained Hamiltonian, and its mixer is the parity-ring XY mixer~\cite{hadfield2019quantum,wang2020xy}, which replaces $e^{-j\beta_lH_M}$ in \eqref{eq:qaoa} by $\prod_ge^{-j\beta_lH_g}$, where $H_g=-\tfrac12\sum_{(i,j)\in g}(X_iX_j+Y_iY_j)$ collects the even or the odd group $g$ of ring edges, together with the closing edge when $K$ is odd. Its initial state is the Dicke state $|\psi_0\rangle=\binom{K}{N}^{-1/2}\sum_{|\bx|=N}|\bx\rangle$, which is prepared deterministically with $\mathcal{O}(KN)$ two-qubit gates~\cite{bartschi2019deterministic}. The mixer preserves the Hamming weight, so every noiseless shot is feasible, and the state of \XYQ is simulated exactly in a space of dimension $\binom{K}{N}$ instead of $2^K$.

The warm-started variant, \WSQ, follows~\cite{egger2021warm} and starts from a product state that is biased toward the set chosen by greedy selection on the surrogate $f$. Qubit $k$ starts in $R_y(\vartheta_k)|0\rangle$, where $R_y(\vartheta_k)=e^{-j\vartheta_kY_k/2}$ and $\vartheta_k=2\arcsin\sqrt{c_k}$, with $c_k=1-\epsilon$ for the users in that set and $c_k=\epsilon$ otherwise ($\epsilon=0.25$). The mixer is the Hamiltonian whose ground state is this product state, and the penalty Hamiltonian provides the cost.

\subsection{Angle Transfer}
The angles of QAOA concentrate across instances drawn from the same distribution~\cite{brandao2018fixed,zhou2020quantum,9605328}, and the energy normalization of Section~\ref{sec:qubo} makes the channel realizations comparable. The angles are therefore trained offline on eight training channels with $K=16$ and transferred unchanged to every test channel, including those with other values of $K$. For every variant, $N$, and $p\le8$, the expected energy is minimized by a limited-memory quasi-Newton method with exact adjoint gradients, started from the best linear ramp on a coarse grid and from the INTERP~\cite{zhou2020quantum} and identity-padded extensions of the depth-$(p-1)$ optimum. The component-wise median of the per-instance optima forms the transferred angles.

\subsection{Sampling and Decoding}
A decision draws $M$ shots. Two decoders map the feasible samples to a schedule: the surrogate decoder returns the sample with the largest $f$, and the exact re-ranking decoder evaluates $R(\cS)$ of every distinct feasible sample with Remark~\ref{rem:reduction} and returns the best one. The second decoder costs $\mathcal{O}(MN^3)$ classical operations. The expected quality of both decoders is computed from the output distribution of \eqref{eq:qaoa} without sampling shots. If the feasible sets are ranked by the decoding key and $q_j$ is the single-shot probability of the set ranked $j$-th, the decoded set is $j$ with probability $T_j^M-T_{j+1}^M$, where $T_j=q_{\rm inf}+\sum_{i\ge j}q_i$ and $q_{\rm inf}$ is the probability of an infeasible shot. If all $M$ shots are infeasible, no schedule is returned and the rate counts as zero. The distributions are stored in 50 logarithmic bins per decade of the rate gap $1-R(\cS)/\Rstar$. The target gap of 1\,\% is a bin edge, so binning leaves the success probability unchanged, and it changed the expected rate ratio by at most \binErrMax\ points on the channels checked at $K=20$ and 24.

\subsection{Scheduler, Circuit Resources, and Complexity}
Algorithm~\ref{alg:qaoa} summarizes the scheduler. The offline stage trains the angles once, and the online stage runs one circuit per scheduling decision without a variational loop.

\begin{algorithm}[t]
\caption{QAOA-based user selection with transferred angles and exact re-ranking}\label{alg:qaoa}
\KwIn{Training channels, channel $\bH$ of the decision, $N$, depth $p$, shots $M$}
\KwOut{Scheduled set $\hat{\cS}$ and HBF precoders}
\textbf{Offline:}\\
\For{\upshape each training channel}{Build $\bG$, $\bPhi$, the PC-QUBO \eqref{eq:pcqubo}, and the normalized $H_C$\;
Minimize the expected energy over $(\bgamma,\bbeta)$ for $p=1,\dots,8$ (ramp, INTERP, padded starts)\;}
Store the component-wise median angles $(\bar{\bgamma},\bar{\bbeta})$\;
\textbf{Online (every scheduling interval):}\\
Build $\bG$, $\bPhi$, $\{r_k\}$, $\{b_{ij}\}$, and the normalized $H_C$ from $\bH$\;
Prepare $|\psi_0\rangle$ and apply \eqref{eq:qaoa} with $(\bar{\bgamma},\bar{\bbeta})$ in each of $M$ shots\;
Discard infeasible samples, declare an outage if none is left, and evaluate $R(\cS)$ of the distinct feasible samples\;
$\hat{\cS}\leftarrow$ the sample with the largest exact sum-rate\;
Compute $\bF_{\rf}$ by \eqref{eq:analog} and $\bF_{\BB}$ for $\hat{\cS}$\;
\end{algorithm}

\begin{proposition}\label{prop:resources}
On a QPU with all-to-all connectivity and native two-qubit rotations, the circuit \eqref{eq:qaoa} with the PC-QUBO cost acts on $K$ qubits and contains
\begin{equation}
n_2=p\binom{K}{2}+\mathbf{1}_{\rm XY}\big(2pK+n_{\rm D}\big)\label{eq:n2}
\end{equation}
two-qubit gates, where $\mathbf{1}_{\rm XY}$ equals one for \XYQ and zero for \PQ and \WSQ, and $n_{\rm D}=\mathcal{O}(KN)$ is the two-qubit gate count of the Dicke state preparation.
\end{proposition}
\begin{IEEEproof}
The coefficients $b_{ij}$ of \eqref{eq:pcqubo} are generically nonzero, so every cost layer $e^{-j\gamma_lH_C}$ contains one rotation $R_{zz}(\theta)=e^{-j\theta Z_iZ_j/2}$ per pair of users, and its field terms are one-qubit rotations. The parity-ring XY mixer applies $e^{j\beta_l(X_iX_j+Y_iY_j)/2}$ on the $K$ edges of a ring, each as one rotation $R_{xx}$ and one $R_{yy}$ about $X_iX_j$ and $Y_iY_j$, whereas the mixers of \PQ and \WSQ consist of one-qubit rotations. The Dicke state is prepared once with $\mathcal{O}(KN)$ gates~\cite{bartschi2019deterministic}.
\end{IEEEproof}

The transpiled Dicke circuits of this study use $n_{\rm D}=(6N-4)K-3N(N+1)+4$ two-qubit rotations, \dickeTwoQKtwenty\ for $K=20$ and $N=8$, against \layerTwoQKtwenty\ per layer of \XYQ, and \eqref{eq:n2} reproduces the gate count of every transpiled all-to-all circuit. On heavy-hex hardware, every $R_{zz}$ rotation costs two controlled-Z gates plus routing, and the \XYQ circuit at $K=20$ and $p=4$ has \routingFactorKtwenty\ times the two-qubit gates of the all-to-all one. Table~\ref{tab:complexity} compares the cost of one decision with that of the classical schedulers, where $I$ denotes the number of tabu iterations. The matrices $\bG$ and $\bPhi$ are common to all schedulers and not counted.

\begin{table}[t]
\centering
\caption{Cost of one scheduling decision}
\label{tab:complexity}
\footnotesize
\setlength{\tabcolsep}{3pt}
\begin{tabular}{@{}lll@{}}
\toprule
Scheduler & Sets evaluated & Operations \\
\midrule
Exhaustive search & $\binom{K}{N}$ & $\mathcal{O}\big(\binom{K}{N}N^3\big)$ \\
Greedy selection & $N(2K-N+1)/2$ & $\mathcal{O}(KN^4)$ \\
SUS & -- & $\mathcal{O}(KNN_t)$ \\
Greedy, one swap & greedy $+\,N(K-N)$ & $\mathcal{O}(KN^4)$ \\
Tabu search & greedy $+\,IN(K-N)$ & $\mathcal{O}(IKN^4)$ \\
PC-QUBO construction & $K(K+1)/2$ & $\mathcal{O}(K^2)$ \\
QAOA, $M$ shots & $\le M$ & $Mn_2$ gates, $\mathcal{O}(MN^3)$ \\
\bottomrule
\end{tabular}
\end{table}
\section{Quantum-Usefulness Framework}\label{sec:framework}
This section compares the quantum and the classical solvers by what a scheduler needs: a set whose exact sum-rate is within a fraction $\epsilon_F$ of the physical optimum $\Rstar$, obtained before the channel changes.

\subsection{Quality, Time-to-Solution, and Regimes}
The quality of a solver that returns the set $\hat{\cS}$ is the expected rate ratio
\begin{equation}
\eta_F=\mathbb{E}\big[R(\hat{\cS})\big]/\Rstar,\label{eq:eta}
\end{equation}
evaluated at the operating budget of the solver (here $M$ shots for QAOA). For a sampling solver, let $p_s$ denote the single-shot probability of returning a feasible set with $R(\cS)\ge(1-\epsilon_F)\Rstar$. With exact re-ranking, $M_{99}=\ln(0.01)/\ln(1-p_s)$ shots (the executable budget is the integer $\lceil M_{99}\rceil$) reach the target with probability 0.99, and the TTS~\cite{ronnow2014defining} of QAOA is expressed as
\begin{equation}
\TTS_Q=T_{\rm build}+N_{\rm circ}T_{\rm job}+M_{99}\,(\tau_{\rm shot}+\tau_{\rm dec}),\label{eq:ttsq}
\end{equation}
where $T_{\rm build}$ is the time to compute the PC-QUBO from $\bG$ and $\bPhi$ (for \WSQ, also its greedy warm start), $N_{\rm circ}$ the number of distinct circuits ($N_{\rm circ}=1$ with transferred angles), $T_{\rm job}$ a fixed latency per circuit, which is set to zero in all results, $\tau_{\rm shot}$ the duration of one shot, and $\tau_{\rm dec}$ the classical re-ranking cost per shot, charged to every shot, which overstates it when samples repeat. The matrices $\bG$ and $\bPhi$, which every solver needs, are excluded from all run times. A classical sampler has the same TTS, with its sampling cost in place of $\tau_{\rm shot}$. A deterministic classical solver $c$ either reaches the target on a channel or not, so its TTS there is its run time $t_c$ or infinite. Since $M_{99}$ follows from the success probability of the test channel, which an online scheduler does not observe, \eqref{eq:ttsq} is a modeled cost and not a stopping rule. A deployable scheduler commits to a budget of $M$ shots before it sees the channel. Its decision then meets the target on channel $j$ with probability $P_j(M)=1-(1-p_{s,j})^M$, and its latency is given by
\begin{equation}
L_Q(M)=T_{\rm build}+N_{\rm circ}T_{\rm job}+M\,(\tau_{\rm shot}+\tau_{\rm dec}).\label{eq:latency}
\end{equation}
Over the channels, $\bar P(M)$ denotes the mean of $P_j(M)$ and $C_{99}(M)$ the share of channels with $P_j(M)\ge0.99$, i.e., with $\lceil M_{99,j}\rceil\le M$. For a deterministic solver, both equal the share of channels on which it meets the target. A scheduler must likewise commit to one classical procedure before it sees the channel, so the classical reference of an operating point is the procedure
\begin{equation}
c^\star=\arg\min_{c\in\mathcal{C}_{99}}\ \mathrm{med}\,\TTS_c,\label{eq:ttsc}
\end{equation}
with the smallest median TTS over the channels among the procedures $\mathcal{C}_{99}$ that reach the target on at least 99\,\% of the channels, which the samplers do by construction of their channel-dependent $M_{99}$. The selection uses the channels on which the per-channel ratio $\Gamma_T=\TTS_Q/\TTS_{c^\star}$ is then evaluated, so $c^\star$ is the retrospective best fixed procedure. For each variant and hardware profile, the depth $p$ is likewise the one with the smallest median TTS. Section~\ref{sec:results} checks both choices by two-fold cross-fitting. The per-channel minimum $\TTS_C^{\rm o}$ over all procedures is the oracle reference: no scheduler can run it, and it bounds every classical TTS from below. With the medians $\tilde M_{99}$ and $\tilde\Gamma_T$ over the channels and the operating budget of $M$ shots, every operating point falls into one of three median-case regimes:
\begin{equation}
\text{regime}=\begin{cases}\text{classical-dominant}, & \tilde M_{99}>M,\\ \text{quality-competitive}, & \tilde M_{99}\le M,\ \tilde\Gamma_T>1,\\ \text{quantum-useful}, & \tilde M_{99}\le M,\ \tilde\Gamma_T\le1.\end{cases}\label{eq:regimes}
\end{equation}
A quantum-useful point certifies neither $C_{99}(M)\ge0.99$ nor a deadline. A wireless deployment adds the real-time condition $L_Q(M)\le T_c$, because the schedule must be computed within the channel coherence time $T_c\approx0.423/f_D$ with Doppler frequency $f_D=vf_c/c_0$ for a user speed $v$, where $c_0$ is the speed of light~\cite{rappaport2002wireless}. At $f_c=28$\,GHz, $T_c$ equals 3.0\,ms for a pedestrian at 1.5\,m/s and 0.15\,ms for a vehicle at 30\,m/s.

\subsection{QPU Timing and Noise Models}
The quantum run time is modeled and the classical parts of \eqref{eq:ttsq} are measured. The duration of one shot is given by
\begin{equation}
\tau_{\rm shot}=d_{2}\tau_{2}+(d-d_{2})\tau_{1}+\tau_{\rm meas}+\tau_{\rm rep},\label{eq:tshot}
\end{equation}
where $d$ and $d_2$ are the depth over the physical gates of the transpiled circuit, without the zero-duration virtual $R_z$ frame updates and the measurement, and its two-qubit depth, $\tau_1$ and $\tau_2$ the one- and two-qubit gate durations, $\tau_{\rm meas}$ the measurement time, and $\tau_{\rm rep}$ the repetition delay between shots. For the \tshotSchedN\ heavy-hex circuits of this study, it falls short of the Qiskit-scheduled duration by \tshotSchedDevMedian\,\% in the median and by at most \tshotSchedDevMax\,\%. The circuits are transpiled with Qiskit~\cite{qiskit2024} to the heavy-hex IBM Heron~r2 target of the \texttt{fake\_fez} calibration snapshot and to an all-to-all basis $\{R_{zz},R_x,R_y,R_z\}$.

Four hardware profiles are compared. The current superconducting (SC) profile takes the median calibration of \texttt{fake\_fez}, with $\tau_1=24$\,ns, $\tau_2=84$\,ns, one- and two-qubit errors $r_1=2.3\times10^{-4}$ and $r_2=3.9\times10^{-3}$, readout error $7.6\times10^{-3}$, $\tau_{\rm meas}=1.56$\,$\mu$s, and the default repetition delay $\tau_{\rm rep}=250$\,$\mu$s. The fast-reset profile shortens $\tau_{\rm rep}$ to 5\,$\mu$s. The projected SC profile is an assumed future device that divides every error rate by ten and uses $\tau_{\rm meas}=0.5$\,$\mu$s and $\tau_{\rm rep}=1$\,$\mu$s. The noise-free all-to-all profile keeps the gate durations and the 1.5\,$\mu$s of measurement and reset of the projected profile, without errors or routing, and is an optimistic bound. Gate and readout errors are described by the white-noise model~\cite{marshall2020characterizing}: a shot returns a sample of the ideal output distribution with probability $F$ and a uniformly random bitstring otherwise, where
\begin{equation}
F=(1-\lambda_2)^{n_2}(1-\lambda_1)^{n_1}(1-\epsilon_{\rm ro})^{K},\label{eq:fid}
\end{equation}
$n_1$ and $n_2$ are the numbers of physical one- and two-qubit gates (virtual $R_z$ gates are error-free), $\lambda_q=r_q\,2^q/(2^q-1)$ is the depolarizing probability of a $q$-qubit gate with average error $r_q$, and $\epsilon_{\rm ro}$ is the readout error. Section~\ref{sec:results} validates \eqref{eq:fid} against density-matrix simulations with the device noise model.

\begin{proposition}\label{prop:noise}
Let $p_Q$ and $p_U$ be the single-shot success probabilities of noiseless QAOA and of uniform sampling over the feasible sets, $A=p_Q/p_U$ the amplification, and $\nu=\binom{K}{N}2^{-K}$ the feasible fraction of all bitstrings. Under the white-noise model, $p_s=Fp_Q+(1-F)\nu p_U$, and noisy QAOA has a larger single-shot success probability than uniform feasible sampling if and only if $A>\nu$ and
\begin{equation}
F>\frac{1-\nu}{A-\nu}.\label{eq:fthr}
\end{equation}
For $A>1$, the simpler condition $F\ge1/A$ is sufficient for strict improvement. For $A\le1$, no fidelity $F\in[0,1]$ yields strict improvement. If $A>1$ and the two-qubit gates dominate, the largest tolerable two-qubit depolarizing probability is $\lambda_2^\star\approx\ln\big((A-\nu)/(1-\nu)\big)/n_2$, and $\Gamma_T\le1$ on a channel only if $\tau_{\rm shot}\le\tau^\star=(\TTS_{c^\star}-T_{\rm build}-N_{\rm circ}T_{\rm job})/M_{99}-\tau_{\rm dec}$.
\end{proposition}
\begin{IEEEproof}
A noisy shot is ideal with probability $F$ and succeeds with probability $p_Q$, and otherwise it is a uniform bitstring, which is feasible with probability $\nu$ and then succeeds with probability $p_U$. The difference $p_s-p_U=p_U[F(A-\nu)-(1-\nu)]$ is positive if and only if $A>\nu$ and \eqref{eq:fthr} holds, and $(1-\nu)/(A-\nu)<1/A$ for $A>1$. Neglecting one-qubit and readout errors, $F\approx e^{-\lambda_2n_2}$, and \eqref{eq:fthr} gives $\lambda_2^\star$. For $A\le1$, the right-hand side of \eqref{eq:fthr} is at least one or $A\le\nu$. The bound on $\tau_{\rm shot}$ is \eqref{eq:ttsq} solved for $\TTS_Q\le\TTS_{c^\star}$.
\end{IEEEproof}

\begin{corollary}\label{cor:noise}
Under the white-noise model, and if every two-qubit rotation of the cost layers is compiled into at least one two-qubit gate, noisy QAOA with the PC-QUBO cost, any angles, and any depth $p$ has a larger single-shot success probability than uniform feasible sampling only if
\begin{equation}
\lambda_2<\frac{2}{pK(K-1)}\Big(\ln\binom{K}{N}-\ln(1-\nu)\Big).\label{eq:lamscale}
\end{equation}
\end{corollary}
\begin{IEEEproof}
Since $p_Q\le1$ and at least one set reaches the target, $A\le1/p_U\le\binom{K}{N}$. With $F\le(1-\lambda_2)^{n_2}\le e^{-\lambda_2n_2}$, condition \eqref{eq:fthr} requires $\lambda_2n_2<\ln\big((A-\nu)/(1-\nu)\big)\le\ln\binom{K}{N}-\ln(1-\nu)$. By assumption, each of the $pK(K-1)/2$ rotations of the cost layers counted in Proposition~\ref{prop:resources} contributes at least one two-qubit gate, so $n_2\ge pK(K-1)/2$.
\end{IEEEproof}

The compilation assumption holds for both targets of this study, with one $R_{zz}$ rotation per pair on all-to-all hardware and two controlled-Z gates on heavy-hex hardware. Under these assumptions, Corollary~\ref{cor:noise} gives a necessary upper bound of order $\mathcal{O}(\ln\binom{K}{N}/(pK^2))$ on the tolerable two-qubit depolarizing probability, whatever the angles. For $K=32$ and $N=8$, the right-hand side of \eqref{eq:lamscale} falls below the depolarizing probability $\lambda_2=\lamFez$ of the median \texttt{fake\_fez} two-qubit gate for $p\ge\pBoundKthirtytwo$, so no such circuit beats uniform feasible sampling at that error rate, whatever its amplification.

\subsection{Conditions for Quantum Usefulness}
The TTS \eqref{eq:ttsq} separates the costs that a faster QPU can remove from those it cannot, which yields a bound that holds for any compiler and any shot duration under the white-noise model.

\begin{proposition}\label{prop:decode}
Let $M_{99}^0$ be the value of $M_{99}$ for the noiseless circuit, and let $A\ge\nu$. Under the white-noise model and the TTS model \eqref{eq:ttsq}, for every shot duration $\tau_{\rm shot}\ge0$ and fidelity $F\le1$, the TTS of QAOA relative to a classical procedure $c$ satisfies
\begin{equation}
\frac{\TTS_Q}{\TTS_c}\ge\frac{T_{\rm build}+M_{99}^0\,\tau_{\rm dec}}{\TTS_c},\label{eq:decbound}
\end{equation}
so QAOA is faster than $c$ on a channel only if $M_{99}^0<(\TTS_c-T_{\rm build})/\tau_{\rm dec}$.
\end{proposition}
\begin{IEEEproof}
By Proposition~\ref{prop:noise}, $p_s=Fp_Q+(1-F)\nu p_U\le p_Q$ whenever $p_Q\ge\nu p_U$, i.e., $A\ge\nu$, and $M_{99}$ decreases with $p_s$, so $M_{99}\ge M_{99}^0$. Dropping the nonnegative terms $N_{\rm circ}T_{\rm job}$ and $M_{99}\tau_{\rm shot}$ from \eqref{eq:ttsq} gives $\TTS_Q\ge T_{\rm build}+M_{99}^0\tau_{\rm dec}$.
\end{IEEEproof}

\begin{corollary}\label{cor:greedy}
Under the assumptions of Proposition~\ref{prop:decode}, on a channel on which greedy selection meets the target with run time $t_{\rm g}>T_{\rm build}$, QAOA with exact re-ranking is faster than greedy selection only if $M_{99}^0<(t_{\rm g}-T_{\rm build})/\tau_{\rm dec}$, i.e., only if its noiseless single-shot success probability exceeds $1-0.01^{\tau_{\rm dec}/(t_{\rm g}-T_{\rm build})}$. If $t_{\rm g}\le T_{\rm build}$, QAOA is never faster.
\end{corollary}

Greedy selection evaluates $N(2K-N+1)/2$ sets of at most $N$ users, \nGreedyEvalKtwenty\ for $K=20$ and $N=8$, and the re-ranking at most one set per shot, so the sample budget of Corollary~\ref{cor:greedy} is of the order of the number of sets that greedy selection evaluates: with the median run times of Section~\ref{sec:results}, between \barGreedyMin\ and \barGreedyMax\ samples for $N=8$ and $16\le K\le32$. The real-time condition $L_Q(M)\le T_c$ similarly caps the budget at $M\le(T_c-T_{\rm build})/(\tau_{\rm shot}+\tau_{\rm dec})$ shots. For $K=20$, a pedestrian channel admits at most \shotsPedIdealKtwenty\ shots when a shot costs only the 1.5\,$\mu$s of measurement and reset of the noise-free profile, but only \shotsPedCurrentKtwenty\ with the 250\,$\mu$s repetition delay of the current SC profile, and a vehicular channel admits \shotsVehIdealKtwenty\ shots at $K=20$ and none at $K=24$, where the PC-QUBO construction alone takes \buildKtwentyfourUs\,$\mu$s, longer than $T_c=\tcVehUs$\,$\mu$s.

\section{Simulation Results}\label{sec:results}
In this section, we evaluate solution quality, reliability, and time-to-solution. Table~\ref{tab:params} summarizes the configuration.

\begin{table}[t]
\centering
\caption{Simulation parameters}
\label{tab:params}
\footnotesize
\setlength{\tabcolsep}{3pt}
\begin{tabular}{@{}l>{\raggedright\arraybackslash}p{0.64\columnwidth}@{}}
\toprule
Parameter & Value \\
\midrule
Arrays, carrier & ULAs with $\lambda/2$ spacing, $N_t=64$, $N_r\in\{1,2,4,8\}$ (default $N_r=4$), $f_c=28$\,GHz \\
Channel & 1 LoS + $N_c=4$ clusters $\times$ $N_{\rm ray}=4$ rays, 3\,dB power decay per cluster, standard deviation of the ray angles $7.5^\circ$ at the BS and $17^\circ$ at the user \\
Rician factor, path loss & $\mathcal{N}(9,5^2)$\,dB; urban-microcell LoS, 4\,dB shadowing~\cite{3gpp38901} \\
User drop & disc of radius $r_h\in\{5,10,20,40\}$\,m at $d_h=80$\,m, or $120^\circ$ sector at 20--100\,m \\
Reference SNR & $\rho\in\{-10,\dots,20\}$\,dB at $d_{\rm ref}=100$\,m (default 10\,dB) \\
Users, RF chains & $K\in\{12,\dots,32\}$, $\Nrf=N\in\{4,6,8,10\}$ (default $K=20$, $N=8$) \\
HBF & phase-only combiner \eqref{eq:combiner}, phase-matched analog, column-normalized ZF (MMSE and DFT-codebook checks) \\
QAOA & $p\le8$, transferred angles (8 training channels, $K=16$) \\
Shots, decoding & $M=2048$, exact re-ranking \\
Classical solvers & exhaustive, greedy~\cite{1510992}, SUS~\cite{1603708}, tabu~\cite{glover1989tabu,11502553}, simulated annealing (one run of 100 sweeps)~\cite{kirkpatrick1983optimization}, mixed-integer programming~\cite{huangfu2018parallelizing} \\
QPU profile & \texttt{fake\_fez}: $\tau_2=84$\,ns, $r_2=3.9\times10^{-3}$, $\epsilon_{\rm ro}=7.6\times10^{-3}$ \\
Monte Carlo & 50 channels per point (20 for the $(K,N)$ grid, 30 for the HBF designs, of which 28 have a feasible DFT-codebook schedule), run times over 50 channels at $K=20$ and 24 with $N=8$ (10 for exhaustive search and MILP) and over 10 elsewhere, single thread on an Intel Core i9-14900K (Python, NumPy, Numba) \\
\bottomrule
\end{tabular}
\end{table}

The reliability of tabu search is quoted over all \nChanAll\ evaluated channel--configuration pairs, which are not independent because channels are reused across SNR values and HBF designs. Every rate is the exact sum-rate \eqref{eq:rate} of the decoded set divided by the exhaustive optimum $\Rstar$ of the same channel, and the quality of a sampling solver is computed from its statevector output distribution, so the results vary over channels only. No QPU is used. A decision meets the target when it is within $\epsilon_F=1$\,\% of $\Rstar$. For a prespecified procedure evaluated on 50 independent channels, 50 successes yield a one-sided 95\,\% exact binomial lower confidence bound of approximately 94\,\% on the coverage. The classical baselines are exhaustive search, greedy selection on the exact sum-rate~\cite{1510992}, SUS, tabu search on the exact sum-rate~\cite{glover1989tabu,11502553} started from the greedy set ($I=2K$ swap iterations), and uniform random sampling of $M$ feasible sets with exact re-ranking. Each iteration makes the best admissible swap, both swapped users stay tabu for $\lfloor\min(N,K-N)/2\rfloor$ iterations unless a swap gives a new best rate, and the best set found is returned. We also stop tabu search after $I\in\{1,2,4,8,16\}$ iterations, where $I=1$ is one best-improvement swap from the greedy set and $I=16$ was added after $I\le8$ missed the target on some channels. Every measured run time includes the initialization. For a deadline, we report the joint probability that a decision meets the rate target and the deadline. Each sampling configuration gets the largest integer budget whose latency \eqref{eq:latency} fits the deadline at the median component times, whereas a deterministic solver is charged its run time on the same channel. Warm-start sampling, the null model of \WSQ, draws from the $p=0$ product-state distribution of \WSQ conditioned on $\sum_kx_k=N$: a feasible set that differs from the greedy surrogate set by $d$ exchanges has probability proportional to $(\epsilon/(1-\epsilon))^{2d}$, and every draw is feasible, whereas the success probability of \WSQ counts infeasible shots as failures. The samples are re-ranked exactly. Greedy selection on $f$ (the warm start of \WSQ), mixed-integer linear programming (MILP)~\cite{huangfu2018parallelizing}, dynamic programming (DP) over the couplings within six angular positions, simulated annealing (SA)~\cite{kirkpatrick1983optimization}, and tabu search are also applied to the PC-QUBO and charged $T_{\rm build}$. Crowding is measured by the mean correlation $\bar\rho$ of $\rho_{ij}=|\bh_i^H\bh_j|/(\|\bh_i\|\|\bh_j\|)$ over the user pairs, and a correlation-penalty QUBO, which replaces $r_k$ by the normalized single-user SNR utility $\log_2(1+P\|\bh_k\|^2/\sigma^2)$ and $b_{ij}$ by $\rho_{ij}^2$, is an alternative encoding.

\begin{figure*}[t]
\centering
\includegraphics[width=\textwidth]{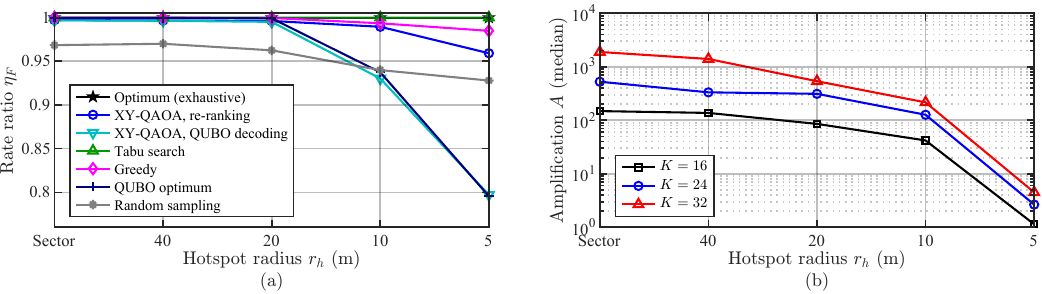}
\caption{Impact of user crowding (hotspot radius $r_h$, sector drop on the left) on (a) the mean rate ratio $\eta_F$ of the schedules for $K=24$ and (b) the median amplification $A$ of \XYQ over random sampling for a schedule within 1\,\% of the optimum ($p=8$, $N=8$, $\rho=10$\,dB, $M=2048$, 50 channels per point).}
\label{fig:crowding}
\end{figure*}

Fig.~\ref{fig:crowding}(a) shows that dispersed users make the problem easy: greedy selection reaches \greedyXSectorKtwentyfour\,\% of the optimum and the PC-QUBO optimum \pcOptSectorKtwentyfour\,\%. As the hotspot shrinks, $\bar\rho$ grows from \rhoBarSectorKtwentyfour\ to \rhoBarRfiveKtwentyfour, and greedy selection drops to \greedyXRfiveKtwentyfour\,\% on average, but it meets the target on only \greedyMetRfive\,\% of the channels and attains \greedyWorstRfive\,\% on the worst one, whereas tabu search meets the target on every tested channel. The PC-QUBO optimum drops to \pcOptRfiveKtwentyfour\,\%, while the median relative third-order M\"obius mass $\sum_{\cT\subseteq\cS,\,|\cT|=3}|m(\cT)|/R(\cS)$ of the QUBO-optimal set $\cS$ grows from \mthreeSector\,\% to \mthreeRfive\,\%, as expected from the coupled triples of Proposition~\ref{prop:exact}. 
The correlation-penalty QUBO loses \heurLossCrowd\,\% at $r_h=5$\,m, against \encLossCrowd\,\% for the PC-QUBO, and \heurLossSector\,\% even for the sector drop, where the PC-QUBO is exact to within \encLossSector\,\%. Exact re-ranking of the same 2048 samples raises \XYQ from \xyFRfiveKtwentyfour\,\% with the surrogate decoder to \xyRRRfiveKtwentyfour\,\%. Fig.~\ref{fig:crowding}(b) shows that the amplification of \XYQ grows with the search space, with medians of \ampMedSectorKsixteen\ and \ampMedSectorKthirtytwo\ for dispersed users at $K=16$ and 32, and falls as the hotspot shrinks, to \ampMedRfiveKtwentyfour\ for $K=24$ at $r_h=5$\,m.

\begin{figure*}[t]
\centering
\includegraphics[width=\textwidth]{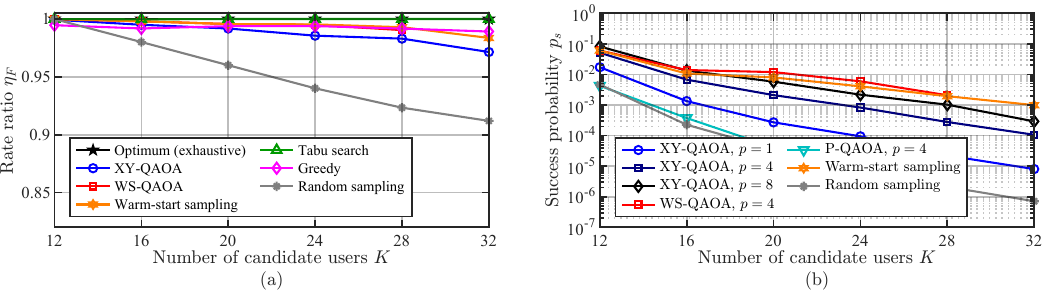}
\caption{Impact of the number of candidate users $K$ on (a) the mean rate ratio $\eta_F$ ($p=4$, $M=2048$) and (b) the median single-shot probability $p_s$ of a schedule within 1\,\% of the optimum ($N=8$, $r_h=10$\,m, $\rho=10$\,dB, 50 channels per point, with \PQ and \WSQ up to $K=28$).}
\label{fig:scaling}
\end{figure*}

Fig.~\ref{fig:scaling}(a) shows that the rate ratio of every sampling solver decreases with $K$, because the number of feasible sets grows from \nFeasKtwelve\ to \nFeasKthirtytwo\ at a fixed budget of 2048 shots: \XYQ falls from \etaXYKtwelve\,\% to \etaXYKthirtytwo\,\% and random sampling to \etaRandKthirtytwo\,\%. Greedy selection stays above \greedyMinK\,\% on average but meets the target on only \greedyMetMinEthree\,\% to \greedyMetMaxEthree\,\% of the channels, and tabu search misses the optimum on \tabuMissEthree\ of the \nEthree\ channels of this sweep. As shown in Fig.~\ref{fig:scaling}(b), the success probability of \XYQ decays more slowly than that of random sampling, so its median amplification at $p=8$ grows from \ampXYEightKtwelve\ to \ampXYEightKthirtytwo, but the median channel at $K=32$ still needs \mNinetyNineMedKthirtytwo\ shots for a 99\,\% chance of meeting the target. Warm-start sampling stays within \wsclMaxGapKsweep\ points of \WSQ in rate ratio. At $p=4$, the median ratio of the single-shot success probability of \WSQ to that of warm-start sampling ranges from \wsAmpOverWsclMin\ to \wsAmpOverWsclMax\ for $12\le K\le28$, so at this depth \WSQ has a quality similar to that of its warm start sampled without QAOA layers.

\begin{table*}[t]
\centering
\caption{Scheduling at $K=20$, $N=8$, $N_r=4$, $\rho=10$\,dB, and $r_h=10$\,m. Quality and coverage use $M=2048$ shots for samplers. Joint is the probability that a decision meets both the 1\,\% target and the pedestrian coherence time (noise-free all-to-all QPU for QAOA), with a separate shot budget that fits this time. $\bar p_s$ is the mean single-shot success probability. Times are median run times for deterministic solvers and medians of channel-specific TTS values for samplers.}
\label{tab:main}
\scriptsize
\setlength{\tabcolsep}{4pt}
\begin{tabular}{@{}lrrrrrrrrr@{}}
\toprule
Method & $\eta_F$ (\%) & $\bar P$ (\%) & $C_{99}$ (\%) & Joint (\%) & $\bar p_s$ & Run time / TTS, & TTS, current & 2Q gates, & 2Q gates, \\
 & & & & & & noise-free all-to-all & SC & heavy-hex & all-to-all \\
\midrule
Exhaustive search & 100.00 & 100 & 100 & 0 & -- & 379.52\,ms & -- & -- & -- \\
Greedy (exact) & 99.38 & 74 & 74 & 74 & -- & 452.6\,$\mu$s & -- & -- & -- \\
SUS & 97.31 & 38 & 38 & 38 & -- & 196.1\,$\mu$s & -- & -- & -- \\
Greedy, one swap ($I=1$) & 99.76 & 86 & 86 & 86 & -- & 858.2\,$\mu$s & -- & -- & -- \\
Tabu (exact), $I=4$ & 99.91 & 94 & 94 & 94 & -- & 1.78\,ms & -- & -- & -- \\
Tabu (exact), $I=16$ & 100.00 & 100 & 100 & 0 & -- & 5.44\,ms & -- & -- & -- \\
Tabu (exact), $I=2K$ & 100.00 & 100 & 100 & 0 & -- & 12.72\,ms & -- & -- & -- \\
Greedy (QUBO) & 93.39 & 26 & 26 & 26 & -- & 144.9\,$\mu$s & -- & -- & -- \\
MILP (QUBO) & 94.10 & 26 & 26 & 0 & -- & 32.32\,ms & -- & -- & -- \\
DP (QUBO) & 93.99 & 24 & 24 & 24 & -- & 506.2\,$\mu$s & -- & -- & -- \\
SA (QUBO) & 94.07 & 24 & 24 & 24 & -- & 234.0\,$\mu$s & -- & -- & -- \\
Tabu (QUBO) & 94.10 & 26 & 26 & 26 & -- & 163.0\,$\mu$s & -- & -- & -- \\
Random sampling & 96.01 & 7 & 0 & 3 & $\ensuremath{3.6\times10^{-5}}$ & 545.87\,ms & -- & -- & -- \\
Warm-start sampling & 99.57 & 84 & 62 & 72 & $\ensuremath{8.0\times10^{-3}}$ & 4.84\,ms & -- & -- & -- \\
P-QAOA, $p=4$ & 96.08 & 8 & 0 & 1 & $\ensuremath{4.1\times10^{-5}}$ & 2.04\,s & 369.23\,s & 2\,419 & 760 \\
XY-QAOA, $p=4$ & 99.18 & 68 & 30 & 10 & $\ensuremath{2.1\times10^{-3}}$ & 236.98\,ms & 542.78\,s & 4\,548 & 1\,588 \\
XY-QAOA, $p=8$ & 99.27 & 72 & 42 & 16 & $\ensuremath{5.8\times10^{-3}}$ & 180.35\,ms & 655.74\,s & 7\,592 & 2\,508 \\
WS-QAOA, $p=4$ & 99.57 & 84 & 74 & 56 & $\ensuremath{1.2\times10^{-2}}$ & 14.48\,ms & 369.04\,s & 2\,419 & 760 \\
WS-QAOA, $p=8$ & 99.63 & 87 & 66 & 65 & $\ensuremath{7.3\times10^{-2}}$ & 7.19\,ms & 423.78\,s & 4\,870 & 1\,520 \\
\bottomrule
\end{tabular}
\end{table*}

In Table~\ref{tab:main}, greedy selection attains \etaGreedyKtwenty\,\% in \greedyTimeKtwenty\,ms, but it meets the target on only \greedyMetKtwenty\,\% of the channels, with \greedyWorstKtwenty\,\% on the worst one. The share is \greedyMetMten\,\% at $\rho=-10$\,dB and \greedyMetCodebook\,\% under the DFT-codebook analog stage, whereas tabu search meets the target on all but \tabuMissTargetAll\ of the \nChanAll\ evaluated pairs, with a worst case of \tabuWorstAll\,\% at $\rho=-10$\,dB. The QUBO-based solvers stop near the rate attained by the surrogate optimum, \etaPCKtwenty\,\%, and meet the target on at most \quboMetMax\,\% of the channels. With re-ranking and 2048 shots, \WSQ and \XYQ at $p=8$ are 99\,\%-reliable on only \covWSKtwenty\ and \covXYKtwenty\,\% of the channels and warm-start sampling on \covWsclKtwenty\,\%, so no sampler with this fixed budget matches the per-channel reliability of tabu search. One swap after greedy selection raises the coverage to \tabuIoneMetKtwenty\,\% in \tabuIoneTimeKtwenty\,ms, and $I=16$ iterations meet the target on \tabuIsixteenMetKtwenty\,\% of the channels. Among the procedures that reach the target on at least 99\,\% of the channels, \fixProcKtwenty\ has the shortest median TTS, \ttsFixKtwenty, so it is the reference $c^\star$ at $K=20$, against \ttsWSIdealKtwenty\ for \WSQ at $p=8$ on the noise-free all-to-all QPU and more than \ttsCurrentMinKtwenty\,s for every variant on the current SC profile. The oracle reference, which picks greedy selection on the exact rate or on the PC-QUBO on \greedyWinsKtwenty\ of the 50 channels, needs only \ttsVbsKtwenty. Within the pedestrian coherence time of \tcPedMs\,ms, the joint success is highest for \bestPedCNameKtwenty, \bestPedCKtwenty\,\%, and reaches \bestPedQKtwenty\,\% for the best QAOA variant, \WSQ at $p=8$ with \budgetPedwspeightKtwenty\ shots on the noise-free QPU. At $K=24$, the corresponding values are \bestPedCKtwentyfour\,\% (\bestPedCNameKtwentyfour) and \bestPedQKtwentyfour\,\% (\budgetPedwspeightKtwentyfour\ shots). The best configurations on both sides were identified on the same 50 channels per setting.

\begin{table}[t]
\centering
\caption{Design choices (means over 50 channels for the encoding, decoder, and shot rows, 20 for the angle and ansatz rows, 10 for the encoding-size rows, and 30 channels other than those of Table~\ref{tab:main} for the HBF and user-array rows, 28 with the DFT codebook, which use \XYQ with $p=8$ and $M=2048$)}
\label{tab:ablation}
\scriptsize
\setlength{\tabcolsep}{4pt}
\begin{tabular}{@{}lrl@{}}
\toprule
Factor and setting & $\eta_F$ (\%) & Other \\
\midrule
\multicolumn{3}{@{}l}{\textit{Encoding ($K=24$, $r_h=10$\,m)}} \\
\quad PC-QUBO optimum & 93.74 & -- \\
\quad correlation-penalty QUBO optimum & 93.85 & -- \\
\multicolumn{3}{@{}l}{\textit{Decoder (\XYQ, $K=20$, $p=8$)}} \\
\quad exact re-ranking & 99.27 & -- \\
\quad QUBO decoding & 93.57 & -- \\
\multicolumn{3}{@{}l}{\textit{Shots (\XYQ, $K=20$, $p=4$)}} \\
\quad $M=128$ & 96.93 & -- \\
\quad $M=512$ & 98.37 & -- \\
\quad $M=2048$ & 99.18 & -- \\
\quad $M=8192$ & 99.59 & -- \\
\multicolumn{3}{@{}l}{\textit{Angles ($K=16$, $p=8$, $M=128$)}} \\
\quad transferred & 98.23 & $p_s=0.0131$ \\
\quad per instance & 98.20 & $p_s=0.0144$ \\
\multicolumn{3}{@{}l}{\textit{Ansatz ($K=16$, $p=8$, $M=128$)}} \\
\quad X mixer, penalty (P-QAOA) & 97.45 & $p_s=0.0038$ \\
\quad warm start (WS-QAOA) & 98.86 & $p_s=0.0911$ \\
\multicolumn{3}{@{}l}{\textit{HBF design ($K=20$)}} \\
\quad ZF, phase matching & 99.54 & greedy 99.52 \\
\quad MMSE, phase matching & 99.53 & greedy 99.53 \\
\quad ZF, DFT codebook & 99.24 & greedy 97.08 \\
\quad MMSE, DFT codebook & 99.35 & greedy 98.20 \\
\multicolumn{3}{@{}l}{\textit{User array ($K=20$)}} \\
\quad $N_r=1$ & 99.47 & greedy 99.65 \\
\quad $N_r=2$ & 99.59 & greedy 99.51 \\
\quad $N_r=4$ & 99.54 & greedy 99.52 \\
\quad $N_r=8$ & 99.29 & greedy 99.53 \\
\quad $N_r=4$, unconstrained combiner & 99.58 & greedy 99.48 \\
\multicolumn{3}{@{}l}{\textit{Encoding size ($K=6$, $N=3$, $p=4$)}} \\
\quad reduced, 6 qubits & 100.00 & feasible 76\,\% \\
\quad full assignment, 18 qubits & 99.97 & feasible 57\,\% \\
\bottomrule
\end{tabular}
\end{table}

Table~\ref{tab:ablation} isolates the design choices at fixed budgets. At $K=24$ and $r_h=10$\,m, the optima of both pairwise models stay at least \ceilingMinGap\ points below the optimal rate, with the correlation penalty slightly ahead of the PC-QUBO. Exact re-ranking adds \rerankGainKtwenty\ points to \XYQ at $K=20$, whereas each fourfold increase of $M$ adds at most \shotGainOne\ points. The transferred angles retain \transferRetention\,\% of the success probability of per-instance angles at $p=8$. The encoding-size rows compare \PQ with the literal encoding of \eqref{eq:p1} ($K\Nrf$ qubits, one-hot penalties of weight $2\lambda_{\rm s}$, X mixer), both with per-instance angles. The analog stage decides whether \XYQ gains over greedy selection: with phase matching the two stay within \hbfPmGap\ points of each other, whereas with the DFT codebook and ZF greedy selection drops to \greedyHBFzfcb\,\% and \XYQ leads. Tabu search finds the optimum on every channel for every precoder. Increasing $N_r$ from 1 to 8 raises the mean optimal sum-rate from \nrRstarOne\ to \nrRstarEight\,bit/s/Hz, while the target coverage of greedy selection ranges from \nrGreedyMetMin\,\% to \nrGreedyMetMax\,\%. For a single LoS path, phase-only combining raises the effective channel power in proportion to $N_r$ and preserves the normalized spatial correlation at the BS.

\begin{figure*}[t]
\centering
\includegraphics[width=\textwidth]{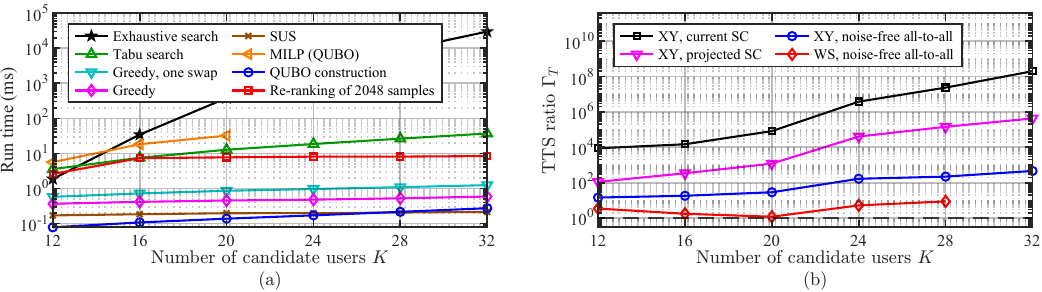}
\caption{Impact of the number of candidate users $K$ on (a) the median single-thread run time of the classical solvers and of the classical steps of QAOA and (b) the median TTS ratio $\Gamma_T$ against $c^\star$ at the best depth of \XYQ (XY) on three QPU profiles and of \WSQ (WS) on the noise-free all-to-all QPU ($N=8$, $r_h=10$\,m, $\rho=10$\,dB, $\epsilon_F=1$\,\%, run times over the channels in Table~\ref{tab:params}, $\Gamma_T$ over 50 channels per point, MILP up to $K=20$, exhaustive search at $K=32$ extrapolated from $K=28$).}
\label{fig:runtime}
\end{figure*}

\begin{figure*}[t]
\centering
\includegraphics[width=\textwidth]{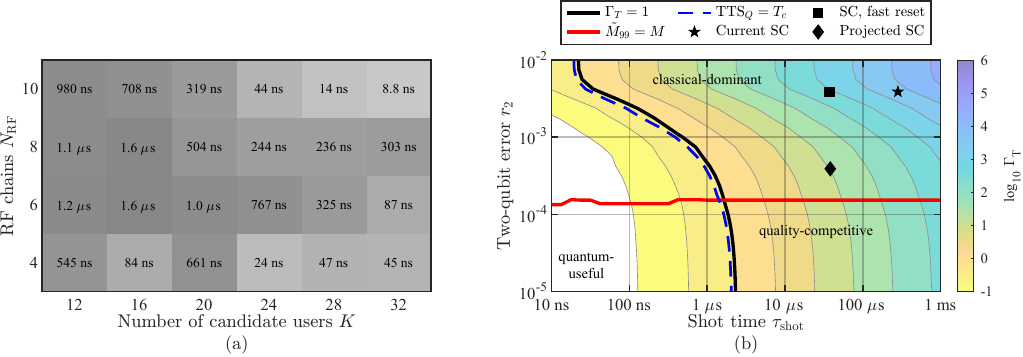}
\caption{Regime maps of \XYQ against $c^\star$ with the re-ranking cost of QAOA neglected: (a) median break-even shot time $\tau^\star$ over $(K,N)$ at the depth that maximizes it for a noise-free all-to-all QPU and (b) median TTS ratio $\Gamma_T$ over the shot time and the two-qubit error for $K=16$ and $N=8$ on an all-to-all QPU, at the depth with the smallest median $\Gamma_T$ among those with $\tilde M_{99}\le2048$, if any, with three SC profiles (dashed: median $\TTS_Q=T_c$ for a pedestrian, $\epsilon_F=1$\,\%, 20 channels per setting in (a), 50 channels in (b)).}
\label{fig:regimes}
\end{figure*}

Fig.~\ref{fig:runtime}(a) shows that exhaustive search follows $\binom{K}{N}$ and reaches \exhTimeKthirtytwo\,s at $K=32$, whereas tabu search stays below \tabuTimeKthirtytwo\,ms and greedy selection below \greedyTimeMax\,ms. The re-ranking of 2048 samples takes \decodeTimeKtwenty\,ms at $K=20$, longer than greedy selection at every $K$. By Corollary~\ref{cor:greedy}, QAOA can outpace greedy selection on the channels where the latter succeeds only with fewer than about \barGreedyKtwenty\ samples at the median run times for $K=20$, whereas the noiseless \XYQ and \WSQ at $p=8$ need medians of \mNinetyNineGreedyOkXYKtwenty\ and \mNinetyNineGreedyOkWSKtwenty\ there. The reference $c^\star$ is \fixList. Fig.~\ref{fig:runtime}(b) shows that $\Gamma_T$ of \XYQ exceeds one at every $K$ on every profile. It grows from \gammaCurrentXYMin\ to \gammaCurrentXYMax\ on the current SC profile and lies between \gammaIdealXYMin\ and \gammaIdealXYMax\ even on the noise-free all-to-all QPU. For \WSQ on that QPU, with \wsDepths, the median per-channel ratio is \gammaWSAtKtwelve, \gammaWSAtKsixteen, \gammaWSAtKtwenty, \gammaWSAtKtwentyfour, and \gammaWSAtKtwentyeight\ at $K=12$, 16, 20, 24, and 28. At $K=20$, the paired bootstrap 95\,\% interval $[\gammaWSCIloKtwenty,\gammaWSCIhiKtwenty]$ from \nBoot\ resamples of the channels includes unity, and $\Gamma_T<1$ on \fracBelowOneWSKtwenty\,\% of the channels, which leaves the direction of the TTS difference uncertain. Selecting $p$ and $c^\star$ again in every resample widens the interval to $[\reselectCIloKtwenty,\reselectCIhiKtwenty]$, because three procedures have similar TTS values. At $K=24$, the interval is $[\gammaWSCIloKtwentyfour,\gammaWSCIhiKtwentyfour]$. When $p$ and $c^\star$ are selected on one half of the channels and evaluated on the other half, the pooled held-out medians are \xfitPooledKtwenty\ and \xfitPooledKtwentyfour\ at $K=20$ and 24, and the selected procedure misses the target on \xfitMissesKtwenty\ and \xfitMissesKtwentyfour\ held-out channels, where $\Gamma_T$ counts as zero. The truncated searches matter for this comparison, because the median at $K=24$ would be \gammaWSoldPortfolioKtwentyfour\ without them. At $K=20$, the QAOA layers cut the median number of samples from \wsclMNinetyNineKtwenty\ to \wsMNinetyNineKtwenty, but each sample costs \tauWSIdealKtwenty\ of circuit time and \decPerSampleKtwenty\ of re-ranking. The median $\Gamma_T$ of \WSQ is at least \gammaWSDecTenMin\ with ten times faster re-ranking on both sides and at least \gammaVbsWSIdealMin\ against the oracle reference. With zero circuit duration, that of \XYQ is at least \zeroCircXYEthreeMin.

Figs.~\ref{fig:regimes}(a) and \ref{fig:regimes}(b) map the median-case regimes of \XYQ under assumptions that favor QAOA, a noise-free QPU in (a) and a free re-ranking of its samples in both panels, whereas $c^\star$ keeps its full cost. In Fig.~\ref{fig:regimes}(a), the break-even shot time against $c^\star$ ranges from \tauStarMin\ to \tauStarMax\ over the 24 settings, \tauStarKtwentyNeight\ at $K=20$ and $N=8$. Every value is far below the repetition delay $\tau_{\rm rep}$ of the current SC profile. In Fig.~\ref{fig:regimes}(b), for $K=16$, noise above $r_2\approx\usefulRtwoMax$ pushes the median $M_{99}$ beyond 2048 shots (classical-dominant), below it QAOA is quality-competitive and becomes quantum-useful only for shots shorter than \usefulTauMax, and the three SC profiles lie one to two orders of magnitude to the right of this corner, with $\Gamma_T$ between \profGammaProj\ and \profGammaCurrent. With the re-ranking cost included, the corner disappears and $\Gamma_T$ stays above \gammaMapDecMin. At $K\ge20$ and $N=8$, \XYQ is classical-dominant even without noise. To the right of the dashed contour, the median TTS of \XYQ exceeds the pedestrian coherence time.

\begin{figure}[t]
\centering
\includegraphics[width=\columnwidth]{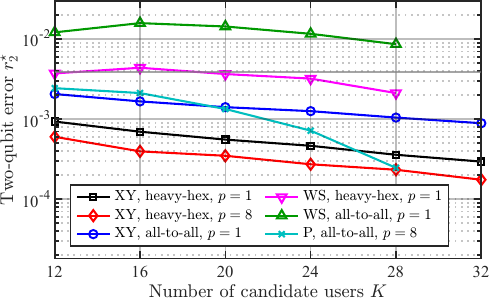}
\caption{Impact of $K$ on the largest two-qubit error $r_2^\star$ at which noisy QAOA beats uniform feasible sampling per shot (median of 50 channels, $N=8$, gray line: median two-qubit error of \texttt{fake\_fez}).}
\label{fig:noise}
\end{figure}

Fig.~\ref{fig:noise} shows the error thresholds of Proposition~\ref{prop:noise}. Against Qiskit Aer density-matrix simulations of 280 transpiled \XYQ and \PQ circuits ($N=4$, $K\in\{8,10\}$, $p\le4$, 20 channels each) with the device noise model of \texttt{fake\_fez}, the white-noise model behind them underestimates the success probability by a median factor of \whiteNoiseFactor\ and errs by at most \whiteNoiseBoErr\ points in the best-of-64 rate ratio, so the model is pessimistic in the median for these circuits. For \WSQ and larger $K$, the thresholds rest on the model. $r_2^\star$ of \XYQ and \PQ decreases with $K$, as Corollary~\ref{cor:noise} anticipates for dense cost layers, whereas that of \WSQ peaks at $K=16$. At $K=20$, \XYQ beats random sampling only below $r_2^\star=\rtwoStarHHKtwenty$ on heavy-hex and \rtwoStarAAKtwenty\ on an all-to-all device, both below the \rtwoFez\ of \texttt{fake\_fez}. \WSQ tolerates \rtwoStarWSHHKtwenty\ on heavy-hex, close to the device error, but against warm-start sampling it keeps its advantage only below \rtwoStarWSvsWsclKHH\ on heavy-hex and \rtwoStarWSvsWsclKAA\ on an all-to-all device, which the projected SC error of $3.9\times10^{-4}$ meets only on the all-to-all device. One-qubit and readout errors scale with $r_2$ as in the snapshot ($r_1=0.06\,r_2$, $\epsilon_{\rm ro}=2r_2$) here and in Fig.~\ref{fig:regimes}(b).

\section{Conclusion}\label{sec:conclusion}
For multi-antenna users with fixed analog combiners, two pairwise matrices suffice to evaluate each candidate schedule. Under weak coupling and zero forcing, the first possible nonzero error term of the quadratic encoding comes from three-user interactions. At $K=24$ in the 5\,m hotspot, the PC-QUBO optimum lost \encLossCrowd\,\% of the optimal sum-rate, while exact re-ranking reduced the gap of \XYQ to \xyGapCrowdRR\,\%. At $K=20$ and 24, \bestPedCNameKtwenty\ met the 1\,\% target within the pedestrian coherence time with probability \bestPedCKtwenty\ and \bestPedCKtwentyfour\,\%, against \bestPedQKtwenty\ and \bestPedQKtwentyfour\,\% for the best tested QAOA configuration on the modeled noise-free all-to-all QPU. The direction of the median TTS difference at $K=20$ is uncertain. The timing estimates start after the common computation of the two matrices, rely on modeled QPU execution, and exclude queueing, compilation, and job latency. Future work will examine combiners that depend on the schedule, imperfect channel knowledge, and measured QPU latency.

\FloatBarrier
\bibliographystyle{IEEEtran}
\bibliography{refs}

\end{document}